\documentclass[11pt,a4paper]{article}
\usepackage{amsmath,amssymb,graphicx}
\usepackage[margin=27mm]{geometry}
\newcommand{\dd}{\mathrm d}
\newcommand{\ii}{\mathrm i}
\newcommand{\one}{\boldsymbol 1}
\newcommand{\tr}{\operatorname{tr}}

\usepackage{microtype}
\usepackage[hidelinks]{hyperref}
\allowdisplaybreaks
\title{The XXX chain, Gaudin magnets and Riemann zeros}
\author{Murray T. Batchelor\\[3pt]\small Mathematical Sciences Institute, Australian National University, Canberra ACT 2601, Australia}
\date{31 December 2026}
\begin{document}
\maketitle
\begin{abstract}
We place a spin at each Riemann zero and ask what the resulting chain can tell us about the zeros themselves. Using the Riemann hypothesis as an external theorem, we take the real zero ordinates as the sites of an inhomogeneous XXX chain. The order of vanishing of the unnormalised spin-one transfer matrix recovers each multiplicity. Exact Bethe states in sectors of increasing spin reversal number give an interval in the essential spectrum of the first nonvanishing derivative. In the rational limit the critical points between distinct zeros are one-spin Gaudin rapidities. The inverse squared norms of the corresponding states obey a diffusion equation under heat evolution. Sharp bounds on their rates of change give tests for multiple zeros and small gaps. A separate arithmetic calculation with 947 detectors gives lower bounds of 71.5205 per cent simple zeros and 85.76025 per cent distinct zeros, both on sufficiently large dyadic intervals and cumulatively. Only the counting argument is formalised in Lean.
\end{abstract}
\section{Introduction}
The prominence of the Riemann hypothesis has long invited a question from mathematical physics. Can the methods which solve an interacting spin chain tell us why the zeros of the Riemann xi function should lie on the critical line? The converse question is equally interesting. If one takes the Riemann hypothesis as given, what kind of integrable model do the zeros determine, and what does its spectrum tell us about them?

We write RH for the assertion that the zeros of $\xi(1/2+\ii z)$ are real. We use RH as an external theorem, proved by Alp\"oge with Claude \cite{alp,leanrh}. The spin construction starts from the resulting real ordinates. In Sec.~\ref{sec:ig051} we first give the arithmetic argument under RH. The Lean proof of the two proportions supplies this premise from the compact formalisation by Sernau and colleagues at Anthropic with Claude \cite{compact,mitcompact}. The location of the sites is then known, but their spacing and multiplicities are separate questions. An independent explanation of the reality of the zeros from integrability would still be of interest.

In the scattering problem of LeClair and Mussardo \cite{lm} the ordinates on the line occur as quantized energies. Sierra \cite{sierra} studies the response of an arithmetic detector near a zero. Here the ordinates enter as the inhomogeneities of an XXX chain \cite{bethe31,baxter}. A zero of order $m$ supplies $m$ spins at the same position. How can one recover $m$ from an operator of the chain? The answer comes from fusing two auxiliary spins. Each physical spin supplies a factor to the fused transfer matrix. One must still show that the operator left after division by all these factors does not vanish at the site.

There is a simple way to see what would be required in the opposite direction. The vacuum eigenvalue is the sum of two shifted xi functions. Reality of its zeros for a sequence of shifts tending to zero would imply RH. We return to this observation in Sec.~\ref{shift}. Our construction of the chain already uses real sites. Its immediate application is to the behaviour of neighbouring zeros, especially when two or more coincide.

A double zero of a real polynomial splits into two zeros a distance
$\sqrt{8t}+O(t)$ apart under the operation $\exp(-t\partial_x^2)$. Between them lies a zero of the derivative. The latter moves very little, but the curvature there changes rapidly. In this paper we follow the quantity
\begin{equation}\label{rdef}
 w=-\frac{F(u,t)}{F_{xx}(u,t)},\qquad F_x(u,t)=0,\qquad F_t=-F_{xx}.
\end{equation}
For an isolated pair described by $F=x^2-2t$ one has $u=0$ and $w=t$. We shall see that no other real zeros can increase the rate of growth beyond this value.

There are two reasons to use the critical point. First, $-w$ is the residue of $F/F_x$ at $u$. At a multiple zero the common factor cancels the would-be pole of this quotient. Secondly, for a polynomial with real simple zeros $x_i$, the equation for $u$ is precisely the one-root Bethe equation
\begin{equation}\label{bethe}
 \sum_i\frac{1}{u-x_i}=0,\qquad
 w^{-1}=\sum_i\frac{1}{(u-x_i)^2}.
\end{equation}
The second expression is the squared norm in the natural rational normalization. The normalization matters since the length of an eigenvector can otherwise be chosen arbitrarily.

The relation between differentiation and matrix compression is classical \cite{pereira}. For consecutive levels of a polynomial derivative array, Gorin and Kleptsyn \cite{gk} obtain the same inverse-square probabilities as in Sec.~\ref{matrix}. Their Gaussian innovation has variance $2w$ in our notation. The rational Gaudin Hamiltonians and their relation to the Yang-Baxter equation are well established \cite{gaudin,mtv}. The critical equation and norm in (\ref{bethe}) are the one-variable case of the master function construction \cite{varchCritical}. Our question is how the norm in (\ref{bethe}) changes when the sites themselves follow the motion of the zeros. The zero dynamics used here goes back, in the Riemann setting, to the study of Lehmer pairs \cite{csv,rt}.

The heat estimates are
\begin{equation}\label{short}
 -2\leq \dot w\leq 1,\qquad
 w(t)=\frac{2t}{m}+o(t)
\end{equation}
where the expansion is for each of the $m-1$ critical points emerging from a zero of multiplicity $m$. In particular, counting the critical points for which $w(t)\leq t$ bounds a multiplicity defect at time zero. The estimate holds before any limit in the height of a Riemann zero is taken. Its usefulness at large heights depends on a distributional question formulated in Sec.~\ref{count}.

The second part of the paper, starting in Sec.~\ref{chain}, can also be read directly after Sec.~2 and the paired product (\ref{pair}). The main operator results are (\ref{vanish}), (\ref{interval}) and (\ref{radius}). Equation (\ref{operatorheat}) relates fusion to the heat calculation. The distinction between the spin of the auxiliary space and the number of reversed physical spins will be important.

The proportion of zeros which are simple is a different question from the multiplicity of a given site. In Sec.~\ref{sec:ig051} we obtain lower bounds of $71.52050001\%$ simple and $85.760250005\%$ distinct zeros, counting all zeros with multiplicity in the denominator. The calculation uses the moment estimates of Xu and the subsequent work of Knausg{\aa}rd and Liu \cite{igXu,igKM,igLiu}. Its connection with the spin problem is the distinction between a site and its repeated labels. The estimates use quadratic forms restricted to the same set of simple zeros. For the distinct count a further step is essential. We use the triangular overlap of a single interval to bound the fraction of labels at sites of multiplicity at least four. The spin spectrum alone gives no such estimate.

\section{The spin chain and its rational limit}
\subsection{One reversed spin}
Put a spin one half at each of $n$ sites. Let $P_{ij}$ exchange two spins and write $|i\rangle$ for the configuration with only spin $i$ reversed. For distinct real inhomogeneities $x_i$ use the shifted Gaudin operators
\begin{equation}\label{ham}
 G_i=\sum_{j\ne i}\frac{1-P_{ij}}{x_i-x_j}.
\end{equation}
The sign is chosen so that the eigenvalue on the state below is $(x_i-u)^{-1}$. Indeed, write $v_j=(x_j-u)^{-1}$. For $j\ne i$ the $j$ component of $G_i v$ is $(v_j-v_i)/(x_i-x_j)=v_i v_j$. The remaining component follows since $\sum_j v_j=0$ and $G_i$ has zero column sums. The constant vector has eigenvalue zero.

For $p(z)=\prod_i(z-x_i)$ there is one root $u_\alpha$ of $p'$ in each open gap. Subtracting the Bethe equations proves orthogonality. Consequently the $n-1$ rows
\begin{equation}\label{basis}
 U_{\alpha i}=\frac{\sqrt{w_\alpha}}{x_i-u_\alpha},\quad
 UU^T=I,\quad U^TU=I-\one\one^T/n
\end{equation}
form an orthonormal basis of the zero-sum space. Equivalently the compression of $\operatorname{diag}(x_i)$ to this space has eigenvalues $u_\alpha$. This follows by projecting $(x_i-u_\alpha)v_i=1$.

\subsection{Keeping the Yang-Baxter parameter}
There is a useful distinction between two ways of resolving a repeated site. Consider
$R(z)=zI+2\ii hP$ with $h>0$. Its difference Yang-Baxter equation follows by expanding in permutations, using $P_{12}P_{23}=P_{13}P_{12}=P_{23}P_{13}$ and the reversed identities. In the transfer matrix
\begin{equation}
 \tr_0 R_{0n}(z-x_n-\ii h)\cdots R_{01}(z-x_1-\ii h)
\end{equation}
the two diagonal vacuum factors are $p(z+\ii h)$ and $p(z-\ii h)$. To see (\ref{ham}), divide out the scalar factors $z-x_i-\ii h$ and expand. The term with a single permutation is scalar. The two-permutation trace is $P_{ij}$, so the non-scalar part at order $(2\ii h)^2$ is $\sum_{i<j}P_{ij}/[(z-x_i)(z-x_j)]$. Taking residues gives (\ref{ham}) up to sign and scalar terms.

For clarity the finite parameter calculation can also be made without expanding. The one-root Baxter expression \cite{baxter}
\begin{equation}
 \frac{p(z+\ii h)(z-u-2\ii h)+p(z-\ii h)(z-u+2\ii h)}{z-u}
\end{equation}
has no pole precisely when
\begin{equation}\label{diff}
 D_hp(u)=\frac{p(u+\ii h)-p(u-\ii h)}{2\ii h}=0.
\end{equation}
The one-spin analysis in this section needs only this polynomial identity.
Even with repeated sites the phase $\sum_i\arg(u-x_i+\ii h)$ decreases strictly from $n\pi$ to zero. Thus (\ref{diff}) has $n-1$ simple real roots. Logarithmic differentiation of the phase equation gives
\begin{equation}\label{jh}
 w_h^{-1}=\sum_i\frac1{(u-x_i)^2+h^2},\qquad
 \frac{\partial u}{\partial x_i}=\frac{w_h}{(u-x_i)^2+h^2}.
\end{equation}
For example, the one-flip amplitudes obtained by dividing the off-diagonal monodromy entry by $2\ii h p(u+\ii h)$, with the sites ordered from the appropriate end, are
\[
 b_j=\frac{1}{u-x_j+\ii h}\prod_{k<j}\frac{u-x_k-\ii h}{u-x_k+\ii h}.
\]
Reversing the order of the chain reverses the product convention. The squared modulus is independent of that convention. Hence the probabilities of finding the reversed spin at the different sites are just the derivatives in (\ref{jh}).

Suppose $m$ sites coincide at $a$. On putting $u=a+hy$, the limiting equation for the internal roots is $\operatorname{Im}(y+\ii)^m=0$. Its roots are simple. For $1\le k<m$,
\begin{equation}\label{cot}
 u_k=a+h\cot(k\pi/m)+O(h^2),\qquad
 w_{h,k}=\frac{h^2}{m\sin^2(k\pi/m)}+O(h^3).
\end{equation}
The $m-1$ missing states are visible before the rational limit. At $h=0$ the rational equation with a single term $m/(u-a)$ would have lost them.

\section{A factorization of the repulsion matrix}\label{matrix}
Return to distinct sites and $h=0$. Write $S_\alpha=1/w_\alpha$, $S=\operatorname{diag}(S_\alpha)$ and
\begin{equation}
 J_{\alpha i}=U_{\alpha i}^2=\frac{\partial u_\alpha}{\partial x_i}.
\end{equation}
Here the square is entrywise. Each row sums to one and each column sums to $1-1/n$. For the inverse-square Laplacian
\begin{equation}
 L_{ij}=-\frac{1}{(x_i-x_j)^2}\quad(i\ne j),\qquad L\one=0,
\end{equation}
two factorizations follow from the same orthogonality relations,
\begin{align}
 2L&=\operatorname{diag}(J^T S\one)-J^T S J,\label{Lsite}\\
 2ULU^T&=S^{1/2}(I-JJ^T)S^{1/2}.\label{Lbethe}
\end{align}
For the first, multiply the $ij$ entry of $J^TSJ$ by $(x_i-x_j)^2$. For $i\ne j$ this gives $\sum_\alpha(U_{\alpha i}-U_{\alpha j})^2=2$. Row sums fix the diagonal. In particular for real $f$,
\begin{equation}\label{var}
 2 f^T L f=\sum_\alpha S_\alpha\left[\sum_i J_{\alpha i} f_i^2
 -\left(\sum_i J_{\alpha i} f_i\right)^2\right].
\end{equation}
Thus the quadratic form measures a sum of variances in single-spin states. To obtain (\ref{Lbethe}), use
$(U_{\alpha i}-U_{\alpha j})/(x_i-x_j)=-\sqrt{S_\alpha}U_{\alpha i}U_{\alpha j}$ in the edge sum. Twice the sum over $i<j$ of $U_{\alpha i}U_{\beta i}U_{\alpha j}U_{\beta j}$ is $\delta_{\alpha\beta}-(JJ^T)_{\alpha\beta}$.

These identities do not simultaneously diagonalize $L$ and the magnets. In fact all off-diagonal entries on the right of (\ref{Lbethe}) are strictly negative. They quantify the coupling between different Bethe states. For just two sites with separation $d$, $J=(1/2,1/2)$, $S=8/d^2$ and the single nonzero eigenvalue of $L$ is $2/d^2$.

\section{Two motions under the heat equation}
\subsection{Zeros and critical points}
Let $F(x,t)=\exp(-t\partial_x^2)p(x)$. Starting with distinct real roots, the zeros move according to
\begin{equation}\label{motion}
 \dot x_i=\frac{F_{xx}(x_i,t)}{F_x(x_i,t)}
 =2\sum_{j\ne i}\frac1{x_i-x_j}.
\end{equation}
The flow is global for positive time. The squared radius has derivative $2n(n-1)$ and the log of the absolute Vandermonde is nondecreasing since (\ref{motion}) is twice its gradient. The linearized equation is $\dot f=-2Lf$. Differentiating (\ref{motion}) once more gives $\ddot x_i=-8\sum_{j\ne i}(x_i-x_j)^{-3}$, the attractive rational Calogero-Moser equations in this normalization. The terms with three different indices cancel in pairs. Only the first order trajectories are relevant here. For the relation between motion of zeros and solvable many-body systems see Calogero \cite{cal}.

As differentiation commutes with heat evolution, the $u_\alpha$ follow the same first order system with one fewer particle. Equivalently $\dot u=J\dot x$. If $L_u$ denotes the corresponding critical-point Laplacian then
\begin{equation}\label{inter}
 \dot J=2JL-2L_u J.
\end{equation}
Indeed, perturb the sites at a fixed time. The tangent vector $f$ is carried to $Jf$ on the next level. Differentiating this relation for arbitrary initial $f$ gives (\ref{inter}).

\subsection{Transport of the residues}
The ratio $R=F/F_x$ has the expansion
\begin{equation}\label{ratio}
 R(z,t)=\frac{z-\bar x}{n}-\sum_\alpha\frac{w_\alpha}{z-u_\alpha},
 \qquad \bar x=\frac1n\sum_i x_i .
\end{equation}
Polynomial division gives the affine term. The heat equation gives
\begin{equation}\label{ratioheat}
 R_t=-R_{zz}-2\frac{F_{xx}}{F_x}R_z.
\end{equation}
At $z=u_\alpha$ write $s=z-u_\alpha$, $R=-w_\alpha/s+c+d s+O(s^2)$ and $F_{xx}/F_x=1/s+g_0+g_1s+O(s^2)$. Comparing residues gives $\dot w_\alpha=2(d+g_1w_\alpha)$. Here $d=1/n+\sum_{\beta\ne\alpha}w_\beta/(u_\alpha-u_\beta)^2$ and $g_1=-\sum_{\beta\ne\alpha}(u_\alpha-u_\beta)^{-2}$. Hence
\begin{equation}\label{diffusion}
 \dot w_\alpha=\frac2n+2\sum_{\beta\ne\alpha}
 \frac{w_\beta-w_\alpha}{(u_\alpha-u_\beta)^2}.
\end{equation}
The forcing is entirely due to the affine term. The transported variable $w-(2t/n)\one$ satisfies precisely the tangent equation at the derivative level. As a check, expansion at infinity gives $\sum_\alpha w_\alpha=n^{-2}\sum_i(x_i-\bar x)^2$, with derivative $2(n-1)/n$. The minimum principle also gives $w_\alpha(t)\ge 2t/n$ if the initial residues are nonnegative. One can start at a small positive time and pass to zero.

\subsection{A sharp rate bound independent of degree}\label{rate}
For a particular critical point put $A_k=\sum_i(u-x_i)^{-k}$ for $k\ge2$. With $g=F_x/F$, the heat equation implies $g_t=-g_{xx}-2gg_x$. At $u$ one has $g=0$, $g_x=-A_2$, $g_{xx}=2A_3$, $g_{xxx}=-6A_4$. It follows that
\begin{align}
 \dot u&=-2A_3/A_2,\\
 \dot w&=-2+6\frac{A_4}{A_2^2}-4\frac{A_3^2}{A_2^3}.
 \label{rateformula}
\end{align}
The motion of $u$ supplies the last term. Dropping it would lose the sharp estimate.

Set $a_i=(u-x_i)^{-1}/\sqrt{A_2}$, so that $\sum_i a_i^2=1$. Cauchy's inequality gives $(\sum_i a_i^3)^2\leq\sum_i a_i^4$, proving the lower bound in (\ref{short}). If $\max a_i^2\leq 1/2$, then $\sum_i a_i^4\leq1/2$ and the upper bound follows. Otherwise let $p=\max a_i^2$ and $q=1-p$. The single largest entry cannot be cancelled by the others in the cubic sum,
\[
 \left|\sum_i a_i^3\right|\ge p^{3/2}-q^{3/2},\qquad
 \sum_i a_i^4\le p^2+q^2.
\]
Consequently
\begin{equation}
 \dot w\le -2+6(p^2+q^2)-4(p^{3/2}-q^{3/2})^2
 =8(pq)^{3/2}\le 1.
\end{equation}
Equality at the upper endpoint requires precisely two nonzero entries of opposite signs and equal magnitude. An isolated pair attains it. The lower endpoint is a limiting value. Take the $2k$ roots $\pm(1+j/k^2)$, $1\le j\le k$. At the central critical point $u=0$ we have $A_3=0$, $A_2\ge k/2$ and $A_4\le 2k$. Hence $\dot w\to-2$ as $k\to\infty$. The proof applies unchanged to a square summable sequence. In particular the function $t-w(t)$ is nondecreasing along every such branch.

\section{A collision viewed in the two parameters}
Write $F(x,0)=(x-a)^m B(x)$ with $B(a)\ne0$. For a real solution analytic near $(a,0)$ the heat equation and the Taylor expansion give
\begin{equation}\label{scaling}
 F(a+2\sqrt t\,y,t)=t^{m/2}\{B(a)H_m(y)+O(\sqrt t)\},
\end{equation}
locally uniformly with derivatives in $y$. Here $H_m$ has leading coefficient $2^m$. Indeed the terms of weight $m$ in $x-a$ and $t$ with weights one and two are $B(a)\exp(-t\partial_x^2)(x-a)^m$. Since the zeros of $H_m$ and $H'_m$ are simple, the nearby zeros and critical points are real for small positive time. This also justifies starting (\ref{motion}) at repeated polynomial roots.

At a zero $y_k$ of $H'_m$, the Hermite equation gives $H''_m(y_k)=-2m H_m(y_k)$. Thus
\begin{equation}\label{split}
 u_k=a+2\sqrt t\,y_k+O(t),\qquad
 w_k=2t/m+O(t^{3/2}),\qquad k=1,\ldots,m-1.
\end{equation}
The inverse squared norms all agree to leading order. For $F(x,0)=(x-a)^m$ they agree exactly, as also follows from (\ref{diffusion}). The sharp rate bound now gives $w_k(t)\le t$ on every subsequent interval of real simple evolution.

\subsection{The joint limit}
The two separations can be made in the same polynomial. Set $h=2\lambda\sqrt t$ and apply $D_h$ to $F(\cdot,t)$. For fixed $\lambda>0$ the internal rapidities, in units of $2\sqrt t$ about $a$, tend to the zeros $y$ of
\begin{equation}
 \frac{H_m(y+\ii\lambda)-H_m(y-\ii\lambda)}{2\ii\lambda}.
\end{equation}
If $z_j$ are the zeros of $H_m$, their limiting weights are
\begin{equation}\label{joint}
 \lim_{t\downarrow0}\frac{w_h}{t}=
 4\left[\sum_{j=1}^m\frac1{(y-z_j)^2+\lambda^2}\right]^{-1}.
\end{equation}
This follows from (\ref{scaling}) and (\ref{jh}). The phase argument proves simplicity of the limiting roots. Letting $\lambda\downarrow0$ recovers (\ref{split}). Rescaling $y=\lambda v$ and sending $\lambda$ to infinity recovers (\ref{cot}) in units of $h$ and $h^2$. The two procedures agree on the dimension of the internal space, but generally resolve it differently.

For instance at $m=4$ the scaled equation is proportional to $y[2y^2-3-2\lambda^2]=0$. At $\lambda=0$ all three values of $w/t$ are $1/2$. As $\lambda\to\infty$ the outer values of $w/h^2$ approach $1/2$ and the central one approaches $1/4$. The distinction is already visible with four sites.

\begin{figure}[ht]
\centering
\includegraphics[width=.91\linewidth]{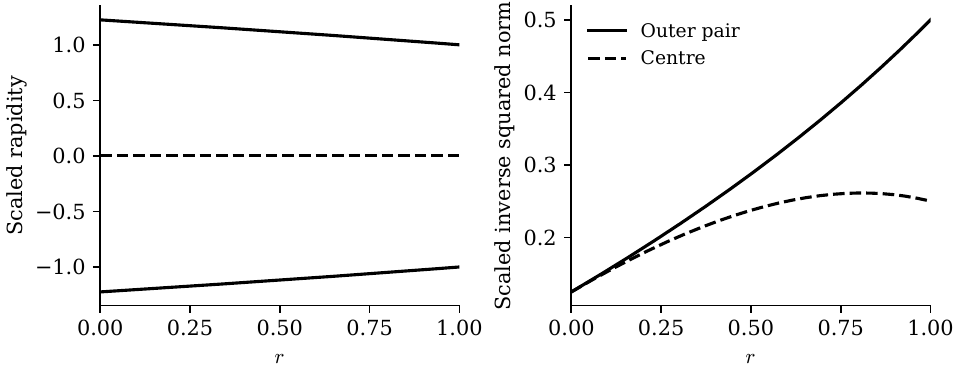}
\caption{Four coincident sites. Left, the three internal rapidities in units of $\sqrt{4t+h^2}$, measured from the collision centre. Right, the corresponding inverse squared norms in units of $4t+h^2$. The two outer branches have identical weight. The abscissa is $r=h^2/(4t+h^2)$, with pure heat evolution at the left and pure XXX separation at the right.}
\end{figure}

\section{Two Ising spins}
For two spins $\sigma_i=\pm1$ with ferromagnetic weight $\exp(K\sigma_1\sigma_2)$ let $M=\sigma_1+\sigma_2$. Apart from a constant the transform with weight $\exp(t M^2+\ii x M)$ is
\begin{equation}
 F(x,t)=e^{4t}\cos 2x+e^{-2K}.
\end{equation}
Thus the heat operation simply increases $K$ by $2t$ up to normalization. This is the elementary instance of the relation between real Fourier zeros and ferromagnetic measures \cite{ly,newman}. For motion of Lee-Yang zeros under variation of an interaction see \cite{hou}. At $K=0$ every zero at time zero is double. For $t>0$ all are simple. The two kinds of stationary points give
\begin{equation}
 w_{\min}=\tfrac14(1-e^{-2K-4t}),\qquad
 w_{\max}=\tfrac14(1+e^{-2K-4t}).
\end{equation}
At $K=0$ the first weight starts as $t-2t^2+O(t^3)$, whereas the second tends to $1/2$. For $K>0$ the original zeros are simple, but $w_{\min}\leq t$ whenever $0<t<1/4$ and $2K\leq-\log(1-4t)-4t$. Thus a weakly coupled pair can pass the same test as a double. The distinction between a sufficient count and an exact count at a single positive time is essential.

\section{The Riemann xi function}\label{count}
\subsection{Passage to an infinite set of sites}
For the classical zero counting formula used below see \cite{tit}. Use ordinary ordinate units
\begin{equation}
 \xi(s)=\tfrac12s(s-1)\pi^{-s/2}\Gamma(s/2)\zeta(s),\quad
 F(x,0)=\xi(\tfrac12+\ii x),\quad F_t=-F_{xx}.
\end{equation}
Equivalently take the Fourier transform of the Riemann kernel multiplied by $e^{t v^2}$, where $v$ is conjugate to $x$. In the convention $H_0(z)=\xi(1/2+\ii z/2)/8$ this is $F(x,t)=8H_{4t}(2x)$. The double exponential decay of the kernel gives joint analyticity and growth bounded by $\exp(O_t(R\log(2+R)))$ on $|x|\le R$ \cite{rt,heat}. We now use RH at time zero. The real-zero preservation theorem of de Bruijn \cite{db} gives reality for $t\ge0$. A multiple zero at positive time would have nonreal neighbours at a slightly earlier time by (\ref{scaling}) with $\sqrt t$ replaced by an imaginary increment in the local scaling. Hence the zeros are simple for $t>0$.

The function is even with $F(0,t)>0$ by the positive Fourier kernel. It has infinitely many zeros, since otherwise its even order-at-most-one factorization would be a polynomial, incompatible with decay on the real axis. Write these zeros as $\pm x_j$ with $x_j>0$ and repeat labels according to multiplicity. The paired product gives
\begin{equation}\label{pair}
 \frac{F_x(z,t)}{F(z,t)}=\sum_{j\ge1}\frac{2z}{z^2-x_j^2}.
\end{equation}
This series converges normally away from its poles since $\sum x_j^{-2}<\infty$. On the real line it decreases strictly across each gap. Its imaginary part is negative in the upper half-plane. There is just one critical point in each gap and no nonreal critical points. All sums $A_k$ in Sec.~\ref{rate} include both signs and are absolutely convergent. In particular the rate proof differentiates the analytic function in (\ref{pair}) in space and uses the heat equation in time. It requires no interchange of a time derivative with an infinite sum over moving zeros.

\subsection{The reciprocal field}
For completeness the analogue of (\ref{diffusion}) can also be derived without truncating the evolution. By (\ref{pair}), $R=F/F_x$ maps the upper half-plane into itself. At $t>0$ its only poles are the critical points, including zero. The Herglotz representation \cite{herg} gives
\begin{equation}\label{herg}
 R(z)=b z+c+\sum_\alpha w_\alpha
 \left(\frac{1}{u_\alpha-z}-\frac{u_\alpha}{1+u_\alpha^2}\right).
\end{equation}
The measure is discrete by continuation through every pole-free real interval with real boundary values. The residue fixes each mass, and $\sum_\alpha w_\alpha/(1+u_\alpha^2)<\infty$. Oddness gives $c=0$. In particular
\begin{equation}
 b=\lim_{Y\to\infty}\frac{R(\ii Y)}{\ii Y}
 =\lim_{Y\to\infty}\left(\sum_{j\ge1}\frac{2Y^2}{Y^2+x_j^2}\right)^{-1}=0 .
\end{equation}
This is the step that removes the affine forcing of the finite system. The order bound for $F_x$ follows by Cauchy's estimate. Its logarithmic derivative therefore has regular linear coefficient $-\sum_{\beta\ne\alpha}(u_\alpha-u_\beta)^{-2}$ at $u_\alpha$. Using (\ref{ratioheat}) locally gives
\begin{equation}\label{inf}
 \dot w_\alpha=2\sum_{\beta\ne\alpha}
 \frac{w_\beta-w_\alpha}{(u_\alpha-u_\beta)^2}.
\end{equation}
Both parts converge absolutely. The $u_\alpha$ in this equation range over the whole line. No assertion about uniqueness for an abstract infinite diffusion is needed.

At time zero let $s_i$ now denote the distinct signed sites with multiplicity $m_i$. In (\ref{herg}) retain only the interstitial critical points. The apparent singularities at multiple zeros cancel, as
\begin{equation}
 R(z,0)=(z-s_i)/m_i+O((z-s_i)^2).
\end{equation}
Taking a derivative at $s_i$ and a divided difference at $s_i,s_j$ gives the exact sum rules
\begin{equation}\label{sum}
 \sum_\alpha\frac{w_\alpha}{(s_i-u_\alpha)^2}=\frac1{m_i},\qquad
 \sum_\alpha\frac{w_\alpha}{(s_i-u_\alpha)(s_j-u_\alpha)}=0\quad(i\ne j).
\end{equation}
Put $J_{\alpha i}=m_i w_\alpha/(s_i-u_\alpha)^2$. Both its row and column sums are one. In particular the weighted version of (\ref{var}) is
\begin{equation}\label{weighted}
 \sum_\alpha S_\alpha\operatorname{Var}_{J_\alpha}(f)
 =\sum_{i<j}\frac{m_i+m_j}{(s_i-s_j)^2}(f_i-f_j)^2
\end{equation}
for real finitely supported $f$. To check the coefficient, multiply $\sum_\alpha S_\alpha J_{\alpha i}J_{\alpha j}$ by $(s_i-s_j)^2$ and expand the square as in (\ref{Lsite}). Equation (\ref{sum}) gives $m_im_j(1/m_i+1/m_j)$. Nonnegative summands justify the rearrangement. This also explains why a single state at a repeated site cannot simply be counted as one of the original labels.

\subsection{Counting on a moving interval}
Let $N$ be the number of positive zero labels at time zero in $(T,2T]$, $D$ the number of distinct sites and $N_s$ the number of simple zeros there. For $N\ge2$ let $a,\ldots,b$ be the original consecutive indices. At positive time take $u_j(t)$ between the $j$th and $(j+1)$st positive zeros, for $a\le j<b$. This convention tracks the original labels, without imposing a new cutoff on the displaced positions. Each ordered zero is locally continuous at positive times by simplicity and the argument principle on bounded contours. At time zero (\ref{scaling}) supplies the ordered branches. Thus the indexing is well defined for every finite time.

Define two counts
\begin{align}
 C_T(t)&=\#\{a\le j<b:w_j(t)\le t\},\\
 E_T(\delta)&=\#\{a\le j<b:x_j(0)<x_{j+1}(0),\ w_j(0)\le\delta\}.
\end{align}
Here $w_j(0)$ is positive for an open gap and is set to zero for a collapsed gap. There are exactly $N-D$ collapsed gaps. Integrating (\ref{short}) yields
\begin{equation}\label{sand}
 N-D\ \le\ C_T(t)\ \le\ N-D+E_T(3t).
\end{equation}
Indeed, for a collapsed gap $w_j(t)\le t$, whereas a counted open gap must have $w_j(0)\le w_j(t)+2t\le3t$. Also $C_T$ is nondecreasing and equals $N-D$ for all sufficiently small positive times at each fixed height. There is no uniformity in this last statement.

Each multiplicity $m\ge2$ contributes $m\le2(m-1)$ nonsimple labels. Hence
\begin{equation}\label{bound}
 D\ge N-C_T(t),\qquad N_s\ge N-2C_T(t).
\end{equation}
One can recover the exact simple count in the small time limit by retaining the locations of consecutive selected gaps. Let $V_T(t)$ count indices incident to at least one selected gap. Then
\begin{equation}\label{incident}
 N-N_s\le V_T(t)\le N-N_s+2E_T(3t),\qquad
 V_T(t)=2C_T(t)-\sum_{j=a}^{b-2} I_j(t) I_{j+1}(t),
\end{equation}
where $I_j$ is the indicator in $C_T$. This follows by taking the union of the endpoints of the selected edges of a path. All nonsimple labels are covered, and each additional selected edge introduces at most two labels. A triple zero illustrates the difference. It contributes two gaps and three endpoints.

\subsection{A finite shift of the xi function}\label{shift}
There is a second way of retaining the lost states, directly at time zero. Write $f(z)=F(z,0)$ and let $q_h=D_h f$ as in (\ref{diff}), with $h>0$. Up to a constant this is the differenced xi function of Lagarias \cite{lag}. We recall the proof of reality and simplicity to fix the phase convention. For $\operatorname{Im}z>0$, the paired product gives
$|f(z+\ii h)|>|f(z-\ii h)|$ by comparison of each distance to a real zero. The lower half-plane gives the opposite inequality. Thus all zeros $v$ of $q_h$ are real. On the real line
\begin{equation}\label{poisson}
 -\frac{\dd}{\dd x}\arg f(x+\ii h)
 =\mathcal P_h(x)=\sum_i\frac{m_i h}{(x-s_i)^2+h^2}>0 ,
\end{equation}
so the zeros are simple. This is the phase construction of Sec.~2 for infinitely many sites. Its finite-shift weight is $w_h(v)=h/\mathcal P_h(v)$. The operator construction in Sec.~\ref{chain} will recover this equation on the infinite chain.

Consider also the sum
\[
 S_h(z)=f(z+\ii h)+f(z-\ii h).
\]
The same modulus comparison and (\ref{poisson}) give only real simple zeros for $S_h$. These scalar facts for the sum and difference belong to the theory of de Branges and Lagarias \cite[Sec.~2]{lag}. For the quotient of the shifted functions see also Suzuki \cite{suz}. By (\ref{vacuum}), $S_h$ is the vacuum eigenvalue of the transfer matrix, while the difference gives the one-spin equation.

Conversely, define $S_h$ directly from $\xi$, without assuming RH. If $S_{h_j}$ has only real zeros for some $h_j\downarrow0$, so does $f$. Indeed $S_{h_j}/2$ tends to $f$ locally uniformly and Hurwitz's theorem applies in each open half-plane. Thus it would suffice to establish this property of the vacuum eigenvalue independently of the reality of the sites. Self-adjointness of the transfer matrix at real spectral parameter only gives real values there. It does not locate the zeros of the eigenvalue as a function of a complex parameter.

A useful identity results from looking at the same array in the other direction. Assign to the site $s_i$ the sum
\begin{equation}\label{dualshift}
 B_i(h)=\sum_{q_h(v)=0}\frac{h^2}{(v-s_i)^2+h^2}
 =-h\operatorname{Im}\frac{q'_h(s_i+\ii h)}{q_h(s_i+\ii h)}
 =h\mathcal P_{2h}(s_i)+h\operatorname{Im}\frac{f'(s_i)}{f(s_i+2\ii h)}.
\end{equation}
The first equality follows from the order bound and reality of $q_h$, by logarithmic differentiation. The last follows by substituting $f(s_i)=0$ in the difference quotient. In particular
\begin{equation}\label{shiftbound}
 m_i\ge2\quad\Longrightarrow\quad B_i(h)=h\mathcal P_{2h}(s_i)\ge m_i/2.
\end{equation}
The direct lower bound on $h\mathcal P_{2h}$ is elementary positivity. The shifted derivative deletes the diagonal contribution in the small $h$ limit at a simple zero, since there the last term of (\ref{dualshift}) tends to $-1/2$. Consequently
\begin{equation}
 N-N_s\le 2\sum_{T<s_i\le 2T}B_i(h),\qquad
 \lim_{h\downarrow0}2\sum_{T<s_i\le 2T}B_i(h)=N-N_s.
\end{equation}
The outer sum counts each distinct site once, the inner sum in (\ref{dualshift}) runs over the entire line. The limit here is at fixed $T$. The shifted test is exact on a pure power $f(z)=(z-a)^m$, $m\ge2$, for every $h$. Indeed the sum over its rapidities is $\sum_{k=1}^{m-1}\sin^2(k\pi/m)=m/2$. Heat splitting and finite shift thus give two ways of recovering the original label count, one by incidence and the other by summing a phase response.

In ordinary zeta notation the first term is evaluated from
$\mathcal P_{2h}(x)=\operatorname{Re}(\xi'/\xi)(1/2+2h+\ii x)$ by the functional equation and conjugation. The second term still depends on the derivative at the original zero. The identity does not replace that term by an absolutely convergent prime series in the critical strip.

There is a version that sums over the original labels throughout. Define
\begin{equation}\label{markdef}
 A_i(h)=\frac{2\ii h f'(s_i)}{f(s_i+2\ii h)} .
\end{equation}
At a multiple site $A_i=0$. At a simple site the paired product implies
\begin{equation}
 |A_i(h)|^2=\prod_{k\ne i}
 \left(1+\frac{4h^2}{(s_i-s_k)^2}\right)^{-m_k}\le1 .
\end{equation}
The factor at $s_i$ itself cancels on dividing out the linear zero. It follows that
\begin{equation}\label{marked}
 N_s\ \ge\sum_{T<s_i\le2T}m_i\left[\theta\operatorname{Re} A_i(h)
 +(1-\theta)|A_i(h)|^2\right],\qquad 0\le\theta\le1.
\end{equation}
Each of the two endpoint sums tends to $N_s$ at fixed height as $h$ decreases to zero. The signed one is singled out by the chain. From (\ref{dualshift}),
\begin{equation}
 \operatorname{Re} A_i(h)=2h\mathcal P_{2h}(s_i)-2B_i(h).
\end{equation}
Thus a marked derivative ratio is exactly a difference of two phase densities, one from the zeros and one from the finite-shift rapidities. The absolute square loses the phase but has a simple evolution in the shift. At a simple site,
\begin{equation}
 -h\partial_h\log|A_i(h)|^2=4h\mathcal P_{2h}(s_i)-2 .
\end{equation}
This follows by differentiating the convergent product. The pointwise bound on $A_i$ itself requires only real zeros. The spin construction supplies the second spectrum in the signed difference.

There is a contour formulation of the signed sum which no longer requires one to identify the simple sites in advance. Take a positively oriented rectangle $\mathcal C$ of half-height $0<d<2h$ about a real interval containing exactly the sites in $(T,2T]$, with neither endpoint a zero. The residue theorem gives
\begin{equation}\label{contour}
 \sum_{T<s_i\le2T}m_i A_i(h)
 =\frac{1}{2\pi\ii}\int_{\mathcal C}
 \frac{2\ii h f'(z)^2}{f(z)f(z+2\ii h)}\,\dd z .
\end{equation}
The shifted denominator has all its zeros below the rectangle. At a zero of order $m$ the integrand has order $m-2$, so that only simple zeros contribute. This makes the arithmetic difficulty particularly transparent. On a contour isolating the original poles one cannot simply move the lower side past the shifted poles without picking up their residues.

\subsection{An arithmetic question at positive time}
At an interstitial critical point of the heat-deformed function, $F_{xx}$ and $F$ have opposite signs. Thus the test is simply
\begin{equation}\label{test}
 I_j(t)=\one\{F(u_j,t)[F(u_j,t)+t F_{xx}(u_j,t)]\le0\}.
\end{equation}
For the Fourier kernel the second factor inserts $1-tv^2$ under the integral. In particular no derivative of a moving ordinate is needed to evaluate the test. The two factors involve the same kernel, at the same stationary point.

The natural squared spacing scale suggests $t_T=c/(\log T)^2$ with fixed $c>0$. A concrete question is to bound
\begin{equation}\label{target}
 \limsup_{T\to\infty}\frac1N\sum_{j=a}^{b-1}
 I_j(t_T)\{2-I_{j+1}(t_T)\},\qquad I_b=0 .
\end{equation}
Any upper bound $\eta$ gives lower simple proportion $1-\eta$ on complete dyadics by (\ref{incident}), and cumulatively by adding consecutive dyadics down to a fixed cutoff. For example $\eta<0.2847949999$ would strictly improve the simple-zero bound of Sec.~\ref{sec:ig051} by a different method. Whether the heat statistic satisfies this estimate remains open. Even for a fixed $c$ the sum needs control of the joint law at neighbouring critical points. Moreover, by (\ref{sand}) a bound on open-gap contamination alone would not bound the number of collapsed gaps.

\section{An infinite XXX chain}\label{chain}
The calculation with $D_h f$ raises a question. Is there a transfer matrix with the two vacuum factors $f(z\pm\ii h)$, acting on a space in which more than one spin can be reversed? A formal substitution in a polynomial eigenvalue does not answer this question. We give a construction under RH, keeping $h>0$ fixed. Throughout the remaining sections we assume RH. In this section and the next, $f(z)=\xi(1/2+\ii z)$.

\subsection{The choice of representation}
List the sites as $y_{2j-1}=x_j$, $y_{2j}=-x_j$, where $x_j$ are the positive ordinates at time zero, with repetitions. Put
\begin{equation}
 p_N(z)=f(0)\prod_{j=1}^N(1-z^2/x_j^2),\qquad
 L_{aj}(z)=\frac{(z-y_j-\ii h)I+2\ii h P_{aj}}{-y_j}.
\end{equation}
The quantum space $\mathcal H$ has orthonormal basis $|E\rangle$ indexed by finite subsets of the positive integers. Precisely the spins in $E$ are down. Thus $\mathcal H=\bigoplus_{k\ge0}\mathcal H_k$, where $|E|=k$ in $\mathcal H_k$, with vacuum $\Omega=|\varnothing\rangle$. With $a$ the two-dimensional auxiliary space define
\begin{equation}\label{mono}
 M_{a,N}(z)=f(0)L_{a,2N}(z)\cdots L_{a,1}(z).
\end{equation}
Each truncation acts as the identity on the unused sites apart from the displayed overall scalar. We take the limit in this representation only.

For $|z|\le R$ the two exchange eigenvalues of $L_{aj}$ are $1-(z+\ii h)/y_j$ and $1-(z-3\ii h)/y_j$. Their moduli are both $1-\operatorname{Re}z/y_j+O_{R,h}(y_j^{-2})$. Since the exchange is self-adjoint, the product of the two operator norms in an opposite pair is at most $1+C_{R,h}/x_j^2$ for large $j$. Thus the products are locally bounded uniformly in $N$.

For a tail $V=L_{a,2M}\cdots L_{a,2N+1}$ let $P$ project onto the up vacuum of that tail, leaving the auxiliary spin free. On its range $PVP$ is diagonal with entries
\[
 \prod_{N<j\le M}\left(1-\frac{(z\pm\ii h)^2}{x_j^2}\right).
\]
Indeed, once a down spin has been deposited it cannot be removed in the same passage. Write $e_N=\sum_{j>N}x_j^{-2}$. Then $\|V\|\le 1+O(e_N)$ and $\|PVP-P\|=O(e_N)$ uniformly on compact sets for large $N$. For $P\psi=\psi$ expand the squared distance to get
\begin{equation}\label{tail}
 \|(V-I)\psi\|^2\le C_{R,h}e_N\|\psi\|^2.
\end{equation}
Apply this to the result of the first $2N$ factors on a vector supported on finitely many sites. Density and the uniform bounds give a locally uniform strong limit $M_a(z)$. It is entire as a bounded-operator-valued function. Indeed, the vector Cauchy integrals for its Taylor coefficients are bounded in operator norm by the usual Cauchy estimates, so the local series converges in norm. This argument does not require norm convergence of the truncations.

\subsection{Yang-Baxter algebra}
Set $\eta=2\ii h$, $R_{ab}(z)=zI+\eta P_{ab}$, and write
\begin{equation}
 M_a(z)=\begin{pmatrix}A(z)&B(z)\\ C(z)&D(z)\end{pmatrix}_a,
 \qquad \tau(z)=A(z)+D(z).
\end{equation}
The finite relation passes to the strong limit since products of uniformly bounded strongly convergent sequences converge strongly. Hence
\begin{equation}\label{rtt}
 R_{ab}(z-v)M_a(z)M_b(v)=M_b(v)M_a(z)R_{ab}(z-v).
\end{equation}
Taking the two auxiliary traces after conjugation at generic $z-v$, and then continuing, gives $[\tau(z),\tau(v)]=0$. The transfer matrix $\tau(z)$ preserves each $\mathcal H_k$. The entries $B$ and $C$ respectively raise and lower the reversal number by one, with $C\Omega=0$. At finite length the identity $\sigma^y_a P_{aj}^{t_a}\sigma^y_a=I-P_{aj}$ gives $\tau_N(z)^*=\tau_N(\bar z)$ by reversing the factors under auxiliary transposition. Here entries at different quantum sites commute. Taking matrix elements proves the same relation in the limit. In particular all the transfer matrices are normal and the ones on the real axis are self-adjoint.

The vacuum relations are
\begin{equation}\label{vacuum}
 A(z)\Omega=f(z+\ii h)\Omega,\quad
 D(z)\Omega=f(z-\ii h)\Omega,\quad C(z)\Omega=0 .
\end{equation}
No infinite trace over quantum states enters these formulae. The role of the paired product is twofold. It gives the entire vacuum factors and controls the part of the monodromy which leaves the vacuum.

\section{More than one reversed spin}\label{multi}
\subsection{The Bethe equations}
We recall the algebraic Bethe ansatz \cite{fad,slav} to specify the shifts. Put $a(z)=f(z+\ii h)$, $d(z)=f(z-\ii h)$ and
\[
 Q(z)=\prod_{j=1}^k(z-u_j),\qquad
 \Psi= B(u_1)\cdots B(u_k)\Omega .
\]
Equation (\ref{rtt}) gives commuting $B$'s and
\begin{align}
 A(z)B(u)&=\left(1-\frac{\eta}{z-u}\right)B(u)A(z)
             +\frac{\eta}{z-u} B(z)A(u),\\
 D(z)B(u)&=\left(1+\frac{\eta}{z-u}\right)B(u)D(z)
             -\frac{\eta}{z-u} B(z)D(u).
\end{align}
Move the diagonal entries to the right. The coefficient of $B(z)\prod_{l\ne j}B(u_l)\Omega$ is
\[
 \frac{\eta}{z-u_j}\left[a(u_j)\prod_{l\ne j}\left(1-\frac{\eta}{u_j-u_l}\right)
 -d(u_j)\prod_{l\ne j}\left(1+\frac{\eta}{u_j-u_l}\right)\right].
\]
For a fixed root order put $g(v)=\eta/v$ and $b(v)=1-g(v)$. For the $A$ term with $j=1$ one exchanges at the first step and retains the diagonal argument thereafter. For $j>1$ the two choices at the first step combine by
\[
 b(z-u_1)g(z-u_j)+g(z-u_1)g(u_1-u_j)=g(z-u_j)b(u_j-u_1).
\]
Induction gives the stated $A$ contribution. Changing $\eta$ to $-\eta$ in the commutation coefficients gives the $D$ contribution. Thus for distinct real roots satisfying
\begin{equation}\label{BA}
 \frac{f(u_j+\ii h)}{f(u_j-\ii h)}
 =\prod_{l\ne j}\frac{u_j-u_l+2\ii h}{u_j-u_l-2\ii h}
\end{equation}
the eigenvalue $\Lambda$ satisfies
\begin{equation}\label{TQ}
 \Lambda(z) Q(z)= f(z+\ii h)Q(z-2\ii h)+f(z-\ii h)Q(z+2\ii h).
\end{equation}
The apparent poles are removable. Here $Q$ is a polynomial attached to a state. We do not assume the existence of an operator $Q$ or completeness of this ansatz.

\subsection{Why the vectors survive the infinite limit}
It is necessary to exclude the zero vector. Fix $k$ real parameters and take the component with the down spins on a block of $k$ consecutive sites far out in the chain. Represent the product of the $B$'s by $k$ auxiliary lines, each entering down and leaving up. Operators on disjoint lines and different sites commute, so the product can be grouped by sites. Before the block all auxiliary spins must remain down and after it all must be up. This follows from conservation of the total number of reversals and the final up spins outside the block.

The exterior therefore contributes nonzero scalar products of the vacuum factors, with nonzero limits for real parameters. Inside the block every site must flip. In the product at site $l$ the leading contribution is $-\eta/y_l$ times the sum of auxiliary raising operators. The error in that local matrix element is $O(|y_l|^{-2})$ for fixed parameters and $k$. The block amplitude, after removing the exterior and overall scalar factors, is consequently
\begin{equation}
 \left(\prod_{l\ {\rm in\ block}}\frac{-\eta}{y_l}\right)
 \left(k!+O\left(\max_{l\ {\rm in\ block}}|y_l|^{-1}\right)\right).
\end{equation}
The factorial counts the assignments of the auxiliary lines to the sites. For a sufficiently distant block this is nonzero. The block is chosen after $k$ and the parameters are fixed. No uniform lower bound on the length of a Bethe vector is needed.

\subsection{Two opposite rapidities}
The evenness of $f$ permits the choice $Q(z)=z^2-u^2$, $u>0$. Either equation (\ref{BA}) gives
\begin{equation}\label{two}
 (u-\ii h)f(u+\ii h)=(u+\ii h)f(u-\ii h).
\end{equation}
Thus the relevant difference is that of $f(z)/z$. The extra factor comes from scattering off the other rapidity. For two distinct real roots the negative Jacobian of the half-phase equations has diagonal entries $\mathcal P_h(u_j)-K$ and off-diagonal entries $K$, where $K=2h/[(u_1-u_2)^2+4h^2]$. At the opposite pair its eigenvalues divided by $h$ are
\begin{equation}\label{channels}
 \frac{\mathcal P_h(u)}{h},\qquad
 \frac{\mathcal P_h(u)}{h}-\frac1{u^2+h^2}.
\end{equation}
The in-phase displacement does not change the scattering phase. The relative displacement does.

As $h\downarrow0$ the limiting equation away from the sites is $u f'(u)=f(u)$. In each gap between distinct positive zeros there is exactly one solution. Indeed
\begin{equation}
 u\frac{f'(u)}{f(u)}=\sum_{j\ge1}\frac{2u^2}{u^2-x_j^2}
\end{equation}
decreases from positive to negative infinity, with derivative $-\sum_j4u x_j^2/(u^2-x_j^2)^2$. Below the first positive zero the sum is negative. The implicit function theorem applied to (\ref{two}) after division of the difference by $2\ii h$ continues each fixed gap solution to $u(h)=u(0)+O(h^2)$. This statement has no uniformity in the gap index.

The two factors in (\ref{channels}) have a direct norm interpretation in the rational limit. Write $a_i=(u-y_i)^{-1}$, $b_i=(-u-y_i)^{-1}$ and $S=\sum_i a_i^2=\sum_i b_i^2$. The rational two-spin vector has components $a_i b_j+a_j b_i$ for $i<j$. The divided difference gives $\sum_i a_i b_i=-1/u^2$, and $a_i-b_i=-2u a_i b_i$. Hence
\begin{align}\label{twonorm}
 \sum_{i<j}(a_i b_j+a_j b_i)^2
 &=S^2+\left(\sum_i a_i b_i\right)^2-2\sum_i a_i^2 b_i^2\notag\\
 &=S(S-u^{-2}).
\end{align}
All the quadratic sums converge absolutely. Strict positivity also follows from the derivative of $u f'/f$ at its crossing. This verifies the two-root Gaudin determinant directly in this normalization \cite{korepin82,korepin}.

At a positive zero $s$ of order $m$, $f(z)/z$ still has order $m$. Thus the $m-1$ internal solutions of (\ref{two}) have exactly the leading displacements (\ref{cot}). Scattering changes the response, but the opposite pair does not supply a second independent count of these collapsed gaps.

As an illustration, the following values are obtained by solving (\ref{two}) in the first three positive gaps. The last column uses the rational solution in (\ref{twonorm}). The numbers are rounded numerical examples, not bounds.
\begin{center}
\begin{tabular}{crrrr}
\hline
Gap & $u(0)$ & $u(0.05)$ & $u(0.10)$ & $S(S-u^{-2})$\\
\hline
1 & 15.477572 & 15.477039 & 15.475442 & 0.404326\\
2 & 22.056437 & 22.055796 & 22.053875 & 1.265145\\
3 & 26.225899 & 26.225360 & 26.223744 & 0.716289\\
\hline
\end{tabular}
\end{center}
The first rapidity for example lies between the first and second positive zeros of $f$. In all three cases halving the shift reduces the displacement by approximately a factor of four.

\section{Fusion and multiplicity}\label{fusion}
\subsection{The auxiliary spin hierarchy}
The number of reversed spins and the spin of the auxiliary representation are different parameters. The first occurs in (\ref{TQ}). To vary the second, take $r$ auxiliary copies at $z_j=z+(r+1-2j)\ii h$, in descending order, and trace the product of their monodromies on the symmetric quotient. Denote the result by $T_r(z)$, with $T_0=I$ and $T_1=\tau$. The quotient here is by the sum of the subspaces antisymmetric in an adjacent pair. Its auxiliary dimension is $r+1$.

At difference $\eta$ the matrix $R(\eta)$ is proportional to the symmetric projector. Equation (\ref{rtt}) therefore makes each such antisymmetric subspace invariant for the ordered product. For a pair centred at $z$, projection onto the singlet gives the quantum determinant
\begin{equation}\label{delta}
 \delta(z)=f(z+2\ii h)f(z-2\ii h).
\end{equation}
For example at one site, putting $v=z-y_j$, the product before division by $y_j^2$ is $(v+\eta P_{aj})(v-\eta+\eta P_{bj})$. In the singlet the two exchanges project to $1/2$ each and their product to $-1/2$. This gives $v^2-\eta^2$. Grouping the factors by sites proves (\ref{delta}) for the truncations with $p_N$ in place of $f$, then (\ref{tail}) gives the limit.

First symmetrize the last $r-1$ spaces by taking the quotient. The remaining kernel of full symmetrization is the image of the first singlet tensored with the symmetric quotient of the last $r-2$ spaces. Indeed the adjacent antisymmetric spaces generate the full kernel, and the image has dimension $2r-(r+1)=r-1$, as does that tensor product. Taking traces on the kernel and quotient gives the fusion recursion \cite{krs,kuniba}
\begin{align}\label{fusionrel}
 T_r(z)={}&\tau(z+(r-1)\ii h)T_{r-1}(z-\ii h)\notag\\
 &-\delta(z+(r-2)\ii h) T_{r-2}(z-2\ii h),\qquad r\ge2.
\end{align}
It follows that the entire hierarchy commutes. We use the unnormalised fused operators, retaining their scalar zeros.

\subsection{A common factor}
In particular the auxiliary spin-one transfer matrix is
\begin{equation}\label{defect}
 T_2(z)=\tau(z+\ii h)\tau(z-\ii h)-\delta(z)I .
\end{equation}
For a finite chain this is the $t$--$W$ relation of
Ref.~\cite{qiaoW}, Eqs.~(2.8)--(2.10) and (A.7), with the scalar
site factor retained. We give the local argument to include coincident
sites and to pass to the infinite chain.
It is self-adjoint on the real axis. The local product above vanishes on the symmetric quotient at $v=0$. In fact $P_{aj}(P_{bj}-I)$ has image antisymmetric in $a,b$, since $P_{aj}P_{bj}P_{aj}=P_{ab}$. The local quotient is consequently divisible by $v$. At a site $s$ of multiplicity $m$ all sufficiently long truncations have the factor $(z-s)^m$. Local strong convergence and Cauchy's formula give
\begin{equation}\label{vanish}
 T_2^{(j)}(s)=0\qquad(0\le j<m).
\end{equation}
Thus $T_2/f$ has removable singularities. This argument gives a lower bound on the order. To see why equality deserves attention, the vacuum value of $T_2$ is
\[
 f(z)\{f(z+2\ii h)+f(z-2\ii h)+f(z)\}.
\]
The braces could vanish at a site.

Already the one-spin states remove this ambiguity. From (\ref{TQ}) the value of $T_2/f$ on a Bethe state at a real site $s$ is
\begin{equation}\label{phasecheck}
 2\operatorname{Re}\left[f(s+2\ii h)\frac{Q(s-3\ii h)}{Q(s+\ii h)}\right].
\end{equation}
If the vacuum eigenvalue of $T_2/f$ vanishes at $s$, $f(s+2\ii h)$ is nonzero and purely imaginary. Taking $Q(z)=z$ works since $f$ is even, $s\ne0$ and the quotient in (\ref{phasecheck}) has nonzero imaginary part. In particular the order in (\ref{vanish}) is exactly $m$. The higher sectors give a stronger, quantitative statement about the range of this coefficient.

\subsection{Real Bethe roots far from the origin}\label{remote}
We show that for each phase $\phi$ there is a sequence of simultaneous transfer eigenvalues, in sectors of increasing spin reversal number, tending locally uniformly to
\begin{equation}\label{twisteig}
 \Lambda_\phi(z)=e^{\ii\phi}f(z+\ii h)+e^{-\ii\phi} f(z-\ii h).
\end{equation}
The transfer matrix is periodic throughout. The phases in (\ref{twisteig}) arise from the roots rather than from an imposed boundary twist.

First, at fixed $h>0$ we have $\mathcal P_h(x)\gg_h\log x$ uniformly for large positive $x$. At $h=1$ we have $\mathcal P_1(x)=\operatorname{Re}(\xi'/\xi)(3/2+\ii x)$ by the functional equation and conjugation. Stirling's formula and $|(\zeta'/\zeta)(3/2+\ii x)|\le\sum_{n\ge2}\Lambda(n)n^{-3/2}<\infty$, with $\Lambda(n)$ the von Mangoldt function, give $\mathcal P_1(x)=\tfrac12\log x+O(1)$. Each Poisson summand at height $h$ dominates $\min(h,h^{-1})$ times the corresponding summand at height one.

Take centres $c_j=X+Lj$, $1\le j\le k$, with $L>4$ fixed, and allow $|u_j-c_j|\le1$. Let $\theta(x)$ be a continuous argument of $f(x+\ii h)$, so $\theta'=-\mathcal P_h$. Put $\psi(d)=\arctan(2h/d)$ for $d\ne0$. The real equations are
\begin{equation}\label{real}
 \theta(u_j)=\pi n_j+\sum_{l\ne j}\psi(u_j-u_l),\qquad n_j\in\mathbb Z .
\end{equation}
Choose $n_j$ to leave error at most $\pi/2$ at the centres. Throughout the box the change in the sum is at most
$4h\sum_{l\ne j}(L|j-l|-2)^{-2}$, bounded independently of $k$. Put $p_X=\inf_{x\ge X}\mathcal P_h(x)$ and $C_{h,L}=8h\sum_{n\ge1}(Ln-2)^{-2}$. For two points in the box the difference of the sums is bounded by $C_{h,L}$ times their maximum distance, using both sides of each row. If $p_X>\pi/2+C_{h,L}$, the right side lies in the image of the corresponding interval under $\theta$. Applying the inverse in each coordinate gives a contraction of the box into itself with constant at most $C_{h,L}/p_X$. This proves existence of a solution in the box, uniformly in the number of boxes.

Represent $\phi$ modulo $2\pi$ by $0<\phi\le2\pi$. Choose
\begin{equation}
 k=\left\lfloor\frac{X}{L}\{\exp(L\phi/(2h))-1\}\right\rfloor.
\end{equation}
As $X\to\infty$, $2h\sum_j u_j^{-1}\to\phi$ by comparison with the integral, and $\sum_j u_j^{-2}=O(1/X)$. Hence on every fixed compact set
\[
 \frac{Q(z\mp2\ii h)}{Q(z)}
 =\exp\left(\pm2\ii h\sum_j u_j^{-1}+O(1/X)\right)
 \longrightarrow e^{\pm\ii\phi}.
\]
This proves (\ref{twisteig}) by (\ref{TQ}). The required sectors can be extremely large at small $h$. This is an existence argument at fixed shift.

\subsection{A spectral interval and the simple zeros}
We use the singular Weyl sequence criterion for the essential spectrum on the full direct sum $\mathcal H$. Choose a subsequence with strictly increasing $k$. The normalized Bethe vectors are mutually orthogonal. For every fixed real $x$, Eq.~(\ref{defect}) on this sequence has eigenvalues tending to
\begin{equation}\label{rangevalue}
 f(x)^2+2f(x)\operatorname{Re}\{e^{2\ii\phi} f(x+2\ii h)\}.
\end{equation}
The orthonormal sequence is weakly null, so the Weyl criterion gives the inclusion
\begin{equation}\label{interval}
 [\,f(x)^2-2|f(x) f(x+2\ii h)|,\
 f(x)^2+2|f(x) f(x+2\ii h)|\,]
 \subseteq \sigma_{\rm ess}(T_2(x)).
\end{equation}
We make no assertion that this exhausts the spectrum. Away from a zero the interval has positive length, whereas at a zero the entire operator vanishes. In particular the real sites can be characterized by $\tau(x+\ii h)\tau(x+\ii h)^*$ being scalar.

At a site $s$ of order $m$, the convergence in (\ref{twisteig}) on complex compact sets permits differentiation. In fact the limiting fused eigenvalue at complex $z$ is $f(z)\{f(z)+e^{2\ii\phi}f(z+2\ii h)+e^{-2\ii\phi}f(z-2\ii h)\}$. The same orthonormal sequence is a sequence of eigenvectors for each derivative. By (\ref{rangevalue}) the essential spectrum of $T_2^{(m)}(s)$ contains the interval centred at zero of radius
\begin{equation}\label{radius}
 2|f^{(m)}(s) f(s+2\ii h)|.
\end{equation}
The quotient $K=T_2/f$ is regular at $s$. Since
$K(s)=T_2^{(m)}(s)/f^{(m)}(s)$, we have
\[
 [-2|f(s+2\ii h)|,2|f(s+2\ii h)|]\subseteq
 \sigma_{\rm ess}(K(s)).
\]
Thus $K(s)$ is noncompact. The order of vanishing of $T_2$ remains
exactly $m$ even modulo compact operators.

Thus the first derivative is zero at every repeated zero and has both signs in its essential spectrum at every simple zero. After multiplication by $h/|f(s+2\ii h)|^2$ the radius for $m=1$ is exactly $|A_i(h)|$ in (\ref{markdef}), used in (\ref{marked}). At a repeated zero the first derivative and the marked ratio both vanish. This identifies the strength of the interval supplied by the remote roots. Replacing its radius by the full operator norm in a lower bound for simplicity would require a separate upper estimate.

\section{Heat splitting of the fused transfer matrix}\label{heatspin}
We can now compare the two developments at a collision without taking the rational limit. Keep $h>0$ fixed and replace $f$ in the construction of Sec.~\ref{chain} by $F(\,\cdot\,,t)$. Use the same Hilbert space by following the ordered positive labels and their negatives. Denote the fused operator by $T_2(z,t)$ and set
\begin{equation}
 K(z,t)=T_2(z,t)/F(z,t).
\end{equation}
This quotient is entire in $z$ by the local factor argument. We need continuity in $t$ only from the right at zero. The issue here is uniform control of the unused spins.

The paired product gives
\begin{equation}
 \sum_{j\ge1}\frac1{x_j(t)^2}=-\frac{F_{xx}(0,t)}{2F(0,t)} .
\end{equation}
The right side is continuous and so is every finite partial sum, since the ordered labels are continuous even at a splitting. On a compact time interval starting at zero the partial sums increase to a continuous limit, hence converge uniformly. The bound (\ref{tail}) therefore holds with tails tending uniformly to zero. The finitely many factors before the tail are continuous, with norms bounded on compact sets. It follows that $T_2(z,t)\to T_2(z,0)$ strongly and locally uniformly in $z$.

Choose a circle enclosing a single zero $s$ of $f$ with multiplicity $m$, with no zero on the circumference. On the circle the denominator stays bounded away from zero for small $t$. Applying Cauchy's formula inside the circle to $K$ acting on any fixed vector gives strong convergence locally uniformly there. Since
$K(s,0)=T_2^{(m)}(s,0)/f^{(m)}(s)$, the scalar expansion (\ref{scaling}) gives
\begin{equation}\label{operatorheat}
 \lim_{t\downarrow0}t^{-m/2}T_2(s+2\sqrt t\,y,t)
 =\frac{H_m(y)}{m!}\,\partial_z^m T_2(s,0).
\end{equation}
The limit is strong, locally uniform in $y$, and the operator coefficient is nonzero by (\ref{phasecheck}). By (\ref{radius}) it even has an interval of essential spectrum. We have used no continuity of the essential spectrum under strong convergence.

For a double zero the leading operator is $(2y^2-1)\partial_z^2 T_2(s,0)$. Its two scalar zeros give the separation $\sqrt{8t}$ of Sec.~1. A vacuum matrix element alone need not see this term. A fixed one-spin state suffices if the vacuum coefficient vanishes. This calculation relates heat splitting to fusion while the Yang-Baxter shift remains finite. It does not identify heat time with that shift, or give an isospectral evolution of the chain.

\section{Simple and distinct zeros}\label{sec:ig051}
We return to the counts of Sec.~\ref{count}. Write $N(I)$ for the
number of positive ordinates in $I$, with multiplicities. A site
of order $m$ contributes one to $D(I)$ and contributes to $N_s(I)$
only for $m=1$. We first use RH to put every zero in the open
critical strip on the line, so that distinct zeros correspond to
distinct ordinates. There is a height $T_0$ such that for every
real $T\ge T_0$ and for both $I_T=(T,2T]$ and $I_T=(0,T]$,
\begin{equation}\label{bothbounds}
 \frac{N_s(I_T)}{N(I_T)}\ge\frac{7152050001}{10^{10}},\qquad
 \frac{D(I_T)}{N(I_T)}\ge\frac{85760250005}{10^{11}} .
\end{equation}
The formal inequalities are written after multiplication by
$N(I_T)$, which is positive for sufficiently large $T$ by the
Riemann-von Mangoldt formula.
At the precision of (\ref{bothbounds}) the first inequality follows
from the second. Indeed, a nonsimple site contributes at least two
labels, so $N-N_s\ge 2(D-N_s)$. We also estimate $N_s$ directly,
with a little more to spare.
The 24-detector calculations include the shared Gram correction
of de la Cerda and the residual estimates of Thomson, combined in the
entry of 22 December 2026 \cite{sofia,igThomson,igBei}. See also
Wiktorowicz \cite{wik}. Larger bounds for both counts have been obtained with 227 and
237 moment coordinates
\cite{laterSimple,laterDistinct,bat227,km237,thomVI}.
On 31 December 2026 a refinement of the 237-coordinate calculation
\cite{bei237} gave a distinct proportion of at least $85.7632583278\%$.
By $N_s\ge 2D-N$ this also gives at least $71.5265166556\%$ simple
zeros, using only the displayed digits. We study the
effect of enlarging the detector space while retaining 181 principal
coordinates.
We shall see why the second estimate in (\ref{bothbounds}) requires
some information about the labels at sites of higher multiplicity.

We use the moment method of Xu \cite{igXu} and the window and marked
mollifier estimates in the Knausg{\aa}rd-Liu calculation \cite{igLiu}.
The gain in our comparison comes from keeping several squares in the comparison
of three multiplicity classes. The real and imaginary products in these
squares involve the same simple zeros. This allows a quadratic form to
be transferred between them. The notation for matrices in this section is local. In
particular we write $D_n$ for the Gram matrix of $n$ detectors.

\subsection{The average and its moments}
Put $D_T=T\log T/(2\pi)$. Fix $\epsilon>0$ and use a nonnegative
height weight $w$ with smooth compactly supported Fourier transform,
$w\geq1$ on $[1,2]$, $w(x)=O(x^2)$ at zero and
$\kappa=\int_{\mathbb R}w\leq1+\epsilon$, as in \cite{igLiu}.
For example, take a smooth cutoff equal to $1+\delta$ on $[1,2]$
and supported in a slightly larger interval in $(0,\infty)$. Divide
by $x$ and truncate its Fourier transform smoothly and symmetrically.
If $g$ is the resulting inverse transform, take $w=x^2|g|^2$.
Convergence in the Schwartz space gives the required majorisation
and integral on choosing $\delta$ and the enlargement small, then the
frequency cutoff large.
Sum over distinct sites $\rho$ of multiplicity $m_\rho$, of either sign
of ordinate, and put
\[
 {\cal E}_T F=\frac{1}{W_T}\sum_\rho m_\rho w(\Im\rho/T)F(\rho),
 \qquad W_T=\sum_\rho m_\rho w(\Im\rho/T)\sim\kappa D_T .
\]
All Gram matrices use $\Re {\cal E}_T(f\overline g)$, with this
same denominator on restriction to any subset.

Here are the precise results used from \cite{igLiu}. The source names
are included to specify both normalisation and range. Fix
$0<\psi<1$, $\theta=\psi/2$ and write $u_n=\log n/\log T$.
A one-variable letter with kernel $h$ supported on $[0,l]$ is
\[
 \sum_{n\le T^{\psi l}}\frac{\Lambda(n)}{\psi\log T}
 h(u_n/\psi)n^{-\rho}.
\]
For a simplex letter of degree $d$ the summand is
$h((u_{p_i}/\psi)_i)\prod_i ((u_{p_i}/\psi)p_i^{-\rho})$.
Sum over primes $p_1<\cdots<p_d$ with $\prod p_i\le T^{\psi l}$.
The length of a product is the sum of its lengths before dilation.
The empty product is one.

\begin{enumerate}
\item The mass and \texttt{word\_mean} clauses of
\texttt{Distinct67.inputs\_of\_RH} give the above mass and the full
Gram limit for regular words of length at most one on \emph{each}
side. It is the pairing of the two dilated kernels. In particular the
factor $\kappa$ cancels.
\item The \texttt{detector\_gram\_spec} and \texttt{mixed\_spec} clauses
of \texttt{inputsM\_of\_RH} give the full detector Gram and the pairing
with any such word, respectively \texttt{Q\_spec\_real} and
\texttt{DeltaSpec}. Each detector is $\zeta'(\rho)/\log T$ times a
Dirichlet polynomial of length $T^\theta$. Its coefficient at $k$ is
\[
 \mu(k)(1-u_k/\theta)^j\quad(c=0),\qquad
 -\mu(k)(\theta-u_k)^j\sum_{p\mid k}u_p^c\quad(c>0).
\]
We take all pairs
\[
 j\ge1,\qquad c=0\ \hbox{or}\ c\ge2,\qquad j+c\le44 .
\]
There are 44 unmarked and $42\cdot43/2=903$ marked rows.
The input theorem of \cite{igLiu} applies separately to every valid
pair. The numerical trial there used 24 detectors. Its size imposes
no restriction on the theorem. All degrees used here are fixed before
taking the height limit. The two restrictions $\theta<1/2$ and
$\psi<1$ apply separately.

The marked mixed estimate uses a mean square of the detector.
This is supplied by the diagonal of the marked Gram estimate. Indeed,
for two tapers the cross term follows by polarisation from the mean
squares at the two tapers and their midpoint. The diagonal is then
inserted in the mixed estimate, as in
\texttt{marked\_mixed\_limit\_uncond\_RH} of \cite{igLiu}.
Thus no auxiliary second moment conjecture enters.
\item The \texttt{loc\_mixed} clause gives limiting nonnegativity
for the window forms below. The mask must take values in $[0,1]$
and vanish at multiplicities below the subtracted multiplicity.
Each multiplier $P\overline Q$ must have $PQ$ of length at most one.
\end{enumerate}

Take the first 27 letters of \texttt{L16} in order. The first four
kernels are $1,u,1+2u/3-4u^2/3,u^3$ on $(0,1/2]$.
The next four are the constant kernel for $d=2,3$, then
$\sum u_i/d$ for $d=2,3$, all on $\sum u_i\le1/2$ in the positive
orthant. The remaining nineteen are $(1-|20u-j|)_+$ for $u>0$,
$j=0,\ldots,19$ with 9 omitted. The last, 28th, letter is the
autocorrelation specified below. Regularity is \texttt{L16\_regular}.
The 181 coordinates $v$ are the real linear combinations of words
specified in the accompanying data. Each word has length at most one.
Use also $z$ consisting of the unit and the first 17 letters.
For products $z_i\overline z_j$ the full Gram reduces to
pairings of $z_i z_l$ with $z_j z_k$. The two lengths are at most one.
No four-letter analytic estimate is required.

Write $\chi=\one_{\{m_\rho=1\}}$. The two per-label observables are
$\chi$ and $1/m_\rho$. Take any sequence $T\to\infty$ along which the
weighted mean of either observable approaches its lower limit.
Pass to a subsequence on which the masses of multiplicities
$1,2,3,\ge4$ and the mean of $1/m_\rho$ all converge.
For each fixed $\psi$ extract limits of the finitely many restricted
Gram entries needed below. This is possible by Cauchy-Schwarz and
the full second moments. Now let $\psi\uparrow1$, extracting again.
The class masses do not depend on $\psi$. The full moments are continuous
at this endpoint by the kernel dilation and detector continuity results
used in \texttt{bfun\_continuous}. No uniform error in $\psi$ is needed.
For example, to evaluate the marked mixed moment, let $x$ be the sum
of the selected prime variables and $y$ the sum of the others in
\texttt{DdG} of \cite{igLiu}. Write $n=j+c+1$ and $b=j!c!/n!$.
Apart from the common alternating sign, the last three terms give
\[
 b\left\{(y-1)(\theta-x)_+^n+
       \frac{c-1}{2(n+1)}(\theta-x)_+^{n+1}\right\}.
\]
Indeed the first integral is $\int_0^{(\theta-x)_+}v^c
(\theta-x-v)^j\,\dd v=b(\theta-x)_+^n$. Inserting a further $v$
or integrating in $x$ to $\theta$ gives the respective factors
$(c+1)/(n+1)$ and $1/(n+1)$ on the next power. The separate
selected mark enters with a minus sign. These conventions fix the
relative scale and sign of the marked rows in \texttt{mixed48.py}.

\subsection{The window terms}
For real windows $g_i$ on $[-1/2,1/2]$ put $c_i=\int g_i$,
$h_{ij}(u)=\int g_i(x)g_j(x-u)\,dx$, $G_{ij}=h_{ij}(0)$.
Let $J_{ij}$ be the one-variable letter of kernel $h_{ij}$ on $(0,1]$.
For a mask supported on multiplicities at least $m$
the matrix entering \texttt{loc\_mixed} is
\[
 \psi^{-1}G_{ij}-J_{ij}-\overline{J_{ji}}-m c_i c_j .
\]
More precisely, multiply its entries by $x_i\overline{x_j}$,
sum against a real positive semidefinite matrix and take the real
average with the mask. Windows may be repeated for different multipliers.
The lower limit is nonnegative. The polynomial calculation uses $G$
in place of $\psi^{-1}G$. The error is bounded by a fixed multiple
of $(\psi^{-1}-1)\sum_i{\cal E}_T|x_i|^2$ by Cauchy-Schwarz.
This tends to zero in the prescribed order since $|P\overline Q|=|PQ|$.
Pointwise positivity of the polynomial is unnecessary.

For widths $a/20,b/20$, $1\le a,b\le20$, use indicators with common
left endpoint $-1/2$. Then $20h_{ab}(u)=\max(0,\min(b,a-20u))$
for $u\ge0$. The missing hat at 9 is recovered on $0<u\le1/2$
from the linear function $10-20u$ by subtracting the hats at
$0,\ldots,8$ with coefficients $10-j$. This fixes the orientation
of both nonsymmetric terms. The scalar window is the even polynomial
\[
 g(x)=\sum_{k=0}^6 b_k P_{2k}(2x),\qquad
 10^5 b=(100000,-18556,6847,-2811,1861,-1340,1040)
\]
on $[-1/2,1/2]$, zero elsewhere, with $P_j$ the Legendre polynomial.
It has integral one. Its autocorrelation is the last kernel.
This last letter is needed to reproduce the coordinate system of
\cite{igLiu}. The separate scalar inequality associated with this
polynomial window in the earlier trial is omitted here, including its
constant term.

\subsection{The comparison on three classes}
Group the labels into classes $1,2,3$ according as $m_\rho=1,2$
or $m_\rho\ge3$. Denote their limiting masses by $p,q,\tau$.
We shall bound the linear combination
\begin{equation}\label{price}
 Y=(1+\gamma)p+q/2,\qquad
 \gamma=\frac{38681358122817}{2^{70}},\qquad p+q+\tau=1 .
\end{equation}
The small positive coefficient $\gamma$ arises in transferring a
quadratic form between two descriptions of the same products.

Use row vectors of fields. Let $V_i$ be the Gram of $v$ restricted to
class $i$, and $O=V_1+V_2+V_3$. Put
$e_{ij}+\ii b_{ij}=z_i\overline z_j$, taking $i\le j$ for $e$ and
$i<j$ for $b$. For $r=e,b$ denote their full and simple Grams by
$K_r,V_r^{\rm s}$. Write $[X]=XX^{\mathsf T}$ and use a dot for the
trace pairing. With $n=947$ the detector versus coordinate matrix $L_n$
satisfies
\begin{equation}\label{detgram}
 \begin{pmatrix}D_n&L_n\\L_n^{\mathsf T}&V_1\end{pmatrix}\succeq0.
\end{equation}
Indeed, every detector vanishes at a multiple zero. Restricting its
pairings to simple sites leaves them unchanged. The lower matrix
$M^-\preceq V_1$ obtained from (\ref{detgram}) will enter just once.

We give details of the finite calculation since the difference between
the required bounds and the estimates is small. All the coefficients
can be taken as fixed trial data. Start on the three classes with
$1,1/2,0$ respectively and subtract the indicated squares and window
forms. The numbers refer to blocks in the supplied data, starting at
zero. The divisor acts on each integer row before squaring.
\begin{center}
\begin{tabular}{lcccc}
\hline
Ordinary squares & Simple & Double & Higher & Divisor\\
\hline
Analytic or complementary & 0 & 1 & 1 & $2^{33}$\\
Even & 2, 7 & 8 & 8 & $2^{34}$\\
Odd & 3, 9 & 10 & 10 & $2^{34}$\\
Other & --- & 11 & 12 & $2^{33}$\\
\hline
\end{tabular}
\end{center}
For row polynomials $f_j$ and scaled real rows $R_j$, an ordinary
square means $\|\sum_j f_jR_j\|^2$. Block 0 gives the factor $X$ in
the $v$ basis. Block 1 has 181 analytic rows $N$ and 26 conjugate
rows $Z_0$ multiplying $\bar u$, where $u$ consists of the first 26
affine factors. The even and odd blocks give factors $X_r$ on simple
sites and $N_r$ on their complement. The imaginary unit drops out of
the odd square. Identical blocks on the last two classes occur on
disjoint sets.

For the step windows use the rows replacing blocks 4 and 5, the
fitted rows of block 6 and the additional rows specified in the
supplement. For each pair of rows multiply the window entry by
$R_iR_j^{\mathsf T}f_i\overline f_j$ and take the real part.
There are also rectangular arrays of coordinates $a_i b'_j$.
For real coefficients $r_{ij}$ the crossed terms on any one class
have mean
\[
 \sum_{i,j,k,l} r_{ij}r_{kl}
 \Re{\cal E}_T\bigl(\one_{\rm class}\,a_i b'_l
                   \overline{a_k b'_j}\bigr)
 ={\cal E}_T\left(\one_{\rm class}
       \left|\sum_{i,j}r_{ij}a_i\overline{b'_j}\right|^2\right).
\]
Thus these terms may also be subtracted. The identity holds even
when several positions represent the same product.

Collect the coefficients left on pairs of coordinates in real symmetric
matrices $R_i$, halving each off-diagonal coefficient. There are
16,471 unordered positions. For any remaining unordered pair $s$
of products write $r_{is}$ for its coefficient on class $i$.
A common upper bound for the absolute contribution of these terms is
\[
 E=\sum_s\max_i|r_{is}|\min_{U\sqcup V=s} n_U n_V
     <4.383492753\,10^{-8}.
\]
Here the union is of the combined index multiset, after taking absolute
values. The minimum is over the available splits and $n_U$ bounds
the full $L^2$ norm of the product with indices $U$. The maximum
over classes suffices by disjointness. Cauchy-Schwarz then uses
only full norms. If $2U=I\sqcup J$ for coordinate keys, one may take
$n_U^4\ge O_{II}O_{JJ}$. Of 14,750 auxiliary pairs, 14,724 have
nonzero final coefficients.

Restoring the indicated squares, dropping blocks 11 and 12 and using
the limiting window inequalities gives
\begin{align}
 p+q/2\ \geq\ &\sum_{i=1}^3 R_i\cdot V_i-E+[X]\cdot V_1
 +\|(1-\chi)(vN+\bar u Z_0)\|^2 \notag\\
 &+\sum_{r=e,b}\left\{[X_r]\cdot V_r^{\rm s}
             +[N_r]\cdot(K_r-V_r^{\rm s})\right\}.
 \label{eq:igretained}
\end{align}
The norm here is a limiting mean square. One can equivalently bound
the complementary term before taking limits.

\subsection{Transfer and projection}
Use a $95$ by $69$ matrix $W$ with $W^{\mathsf T}W\preceq I$ and
write $F=NW$. The complementary term in (\ref{eq:igretained}) is
at least $[F]\cdot(O-V_1)-10^{-12}$. Indeed right multiplication
by $W$ contracts the norm. Cauchy-Schwarz bounds the cross term
by $2\|vF\|\|\bar u Z_0W\|$, whose square is less than $10^{-24}$.

The first 125 entries of $v$ are linear combinations of $z_i z_j$.
Extend a symmetric matrix $J$ on these coordinates by zeros.
The identities
\[
 \Re(z_i z_j\overline{z_k z_l})=e_{ik}e_{jl}-b_{ik}b_{jl},
 \qquad b_{ij}b_{kl}=e_{ik}e_{jl}-e_{il}e_{jk}
\]
give two forms $C_e,C_b$ by transferring $J$ and the constant
$\gamma$ with the first identity and adding multiples of the second.
As $z_0=1$, multiplication by the same indicator $\chi$ gives
\[
 C_e\cdot V_e^{\rm s}+C_b\cdot V_b^{\rm s}=J\cdot V_1+\gamma p.
\]
For $r=e,b$ the trial satisfies
$H_r\succeq0$ and $[X_r]-[N_r]+C_r+H_r\succeq0$.
Pair these with $K_r-V_r^{\rm s}$ and $V_r^{\rm s}$ respectively.
Adding $\gamma p$ to (\ref{eq:igretained}) now yields
\begin{align}
 Y&\ge K_0+\sum_{i=1}^3 B_i\cdot V_i,\label{classbound}\\
 K_0&=([F]-H_v)\cdot O+
 \sum_{r=e,b}([N_r]-H_r)\cdot K_r-10^{-12}-E,\notag\\
 B_1&=R_1+[X]-[F]-J+H_v,\qquad B_i=R_i+H_v\quad(i=2,3).\notag
\end{align}
Adding the same $H_v$ on each class and subtracting its pairing
with $O$ leaves the expression unchanged.

Let $P$ select the constant coordinate, so that $P_{00}=1$ is its
only nonzero entry. With $\alpha=(1+\gamma,1/2,0)$ put
\[
 t_0=\frac{18064332223}{5000000000000},\qquad
 A_i=B_i-Z-t_0\alpha_i P.
\]
The common symmetric matrix $Z$ has no sign restriction. All three
$A_i$ are positive definite. For a rational matrix $B/d$ the
integer check constructs a matrix $U$ and tests positive strict
diagonal dominance of $2^{600}B-dUU^{\mathsf T}-2^{399}dI$,
after a common permutation of rows and columns. This proves
$B/d\succ 2^{-201}I$. Since $\sum_i\alpha_i P\cdot V_i=Y$,
(\ref{classbound}) gives
\begin{equation}\label{newconstant}
 Y\geq\frac{K_0+Z\cdot O+A_1\cdot M^-}{1-t_0}
 \geq C,\qquad C=\frac{857602527261497345886052}{10^{24}}.
\end{equation}
In particular the division by $1-t_0$ applies to the whole numerator.

To obtain $M^-$ start with (\ref{detgram}) with the lower right
block replaced by zero. We carry $V_1$ as an unevaluated addition
to this block. Round entries down in units of $2^{-768}$ and add
$n+181$ units on the diagonal. This increases the matrix in quadratic
form order by the row sum bound. At a positive integer pivot $a$ with
column $x$, replace $2^{768}x_j/a$ by its truncation towards zero.
Multiplying by $x_k$ and shifting back loses at most
$\lfloor\max_j|x_j|/2^{768}\rfloor+2$ integer units per entry.
Add this bound times the trailing dimension on the diagonal at
each step. The Schur complement including $V_1$ stays positive
semidefinite. Negate the final computed block, round down in units
of $2^{-160}$ and subtract 181 such units on its diagonal. This gives
$M^-\preceq V_1$ without any condition number estimate.

The two terms $K_0+Z\cdot O$ and $A_1\cdot M^-$ are respectively
$0.70425091858516643935\ldots$ and $0.15025320528278368604\ldots$.
The final division in (\ref{newconstant}) uses the unrounded values.
For the two thresholds in (\ref{bothbounds}) it would even suffice to
round these two terms down at the last places displayed. The file
\texttt{scalars.py} checks this directly.

\subsection{A window for the higher multiplicities}
By (\ref{price}),
\[
 (1+2\gamma)p=2Y-1+\tau,\qquad
 p\ge\frac{2C-1}{1+2\gamma}>0.7152050001 .
\]
For the distinct count write $h_*$ for the limiting mean of
$\one_{\{m_\rho\ge3\}}/m_\rho$, and $d_*=p+q/2+h_*$.
The direct estimate $d_*\ge C/(1+\gamma)$ gives only
$0.857602499162\ldots$. Rounding this upwards would lose the
distinction at issue.

Take the single window $g=\one_{[-1/2,1/2]}$, with scalar multiplier
one. Its overlap at $0\le u\le1$ is $1-u$. Let $u_3$ be the limiting
mass of labels at sites with $m_\rho>3$. In the local inequality take
the mask $1\le m_\rho\le3$ with subtraction 1 and the mask $m_\rho>3$
with subtraction 4. Both masks satisfy the required support condition.
Add before taking the height limit. The two prime terms then involve
the full mean. Pairing the triangular overlap with the empty word gives
\[
 \lim_{T\to\infty}\Re{\cal E}_T J_{gg}
 =-\frac1\psi\int_0^\psi u(1-u/\psi)\,\dd u=-\frac{\psi}{6}.
\]
Consequently $1+3u_3\le\psi^{-1}+\psi/3$. Letting $\psi\uparrow1$
gives $u_3\le1/9$. This is a bound on the mass of labels, with each
site of multiplicity $m$ represented $m$ times.

The triple sites alone give $3h_*\ge\tau-u_3$. With
$\beta=\gamma/(1+2\gamma)$ we have
\begin{align}
 d_*&=Y-\gamma p+h_*=\frac{Y+\gamma}{1+2\gamma}
       -\beta\tau+h_*\notag\\
 &\ge\frac{C+\gamma}{1+2\gamma}
       +(1/3-\beta)(\tau-u_3)-\beta u_3
 \ge\frac{C+\gamma-\gamma/9}{1+2\gamma}>0.85760250005 .
 \label{distinctshort}
\end{align}
For an exact check of the last step,
\[
 C-0.85760250005-0.7152050001\gamma-\gamma/9
     >1.3775\,10^{-10}.
\]
Thus no upper bound on the largest multiplicity is required.
The lower bounds from this split, rounded down, are
$71.5205007656\%$ simple and $85.7602500187\%$ distinct.

\subsection{Verification of the calculation}
The bounds in (\ref{bothbounds}) are the conclusion of the Lean
theorem \texttt{IG183.both183}. Its only mathematical premise is the
Riemann hypothesis. The conclusion uses one height for both counts
and both intervals. It is useful to distinguish this statement from
the slightly sharper numerical estimates just obtained. The latter
come from the short split at multiplicity three. The formal proof
deduces the simple count from the distinct count. It does not require
the spin chain or the heat evolution.

There are two ways of checking the detector comparison. The preceding
elimination gives a rational lower enclosure. For the formal calculation
one can avoid elimination in the proof itself. Let $H$ be a real
$947\times181$ matrix. Evaluating the quadratic form in
(\ref{detgram}) on $(-Hx,x)$ gives
\[
 V_1\succeq L_n^{\mathsf T}H+H^{\mathsf T}L_n-H^{\mathsf T}D_nH .
\]
The entries of the chosen $H$ are integers divided by $2^{288}$.
With $V$ the rational comparison matrix used in the formalisation,
the exact identity is
\[
 L_n^{\mathsf T}H+H^{\mathsf T}L_n-H^{\mathsf T}D_nH-V=G,
 \qquad G\succeq0 .
\]
Thus $V_1\succeq V$. Any proposed $H$ suffices once its gap has been shown to be positive semidefinite. The equality is \texttt{IG183.projection} and
has no hypothesis. Positivity of the gap is checked separately.

The formal calculation retains the 181 principal coordinates in a larger
system of 536 analytic coordinates. The bounds on the remaining products
are implemented by positive semidefinite forms of order two. For the
analytic and conjugate parts $f$ and $e$ after contraction we use
\[
 |f+e|^2\ge (1-\eta)|f|^2-(\eta^{-1}-1)|e|^2,\qquad \eta=2^{-50}.
\]
This gives a slightly different allowance from that in Section 12.4.
The three classes account for $23\,611$, $33\,104$ and $33\,104$
signed coefficients. The second and third classes enter the cancellation identities. Rounding each contribution to \texttt{exactPrice class0} downwards in units of $2^{-100}$ gives the lower bound
$1087140358441555821507303010406/2^{100}$ for the formal comparison. This bound is separate from (\ref{newconstant}).
The moment evaluations in \texttt{IG181.moments181} and the contractions
in \texttt{IG182.contractions} enter \texttt{IG183.both183} through
\texttt{IG183.transfer}. Only the weaker comparison stated below is
needed for the counting argument.

For clarity, the formal proof keeps $\psi=99/100$ in the
single window instead of taking the limit $\psi\uparrow1$. It
uses the smaller comparison constant $c=0.85760252726$.
Writing $\delta=10^{-12}$ and
\[
 B=1+\gamma-c+\frac{\gamma}{3}
         \left(\psi^{-1}-1+\frac{\psi}{3}\right),
\]
the scalar inequality in \texttt{IG160.bound\_cost} is implied by
\[
 (1+\delta)B+2\delta+\frac{2\gamma\delta}{3}
 <(1+2\gamma)(1-0.8576025001).
\]
The factor $1+\delta$ allows for the mass of the height weight.
The remaining errors allow for the moment estimates at finite height.
The difference between $0.8576025001$ and $0.85760250005$ leaves
room for the passage to both intervals in (\ref{bothbounds}).

The calculation starts from the conditional moment estimates of
\cite{igLiu}. It includes the evaluation of the 448,878 entries in
one triangle of $D_n$, all 171,407 entries of $L_n$ and the 32,761
ordered entries of the last matrix identity. Of the mixed entries,
$903\cdot181$ come from the marked rows and $44\cdot181$ from
the ordinary rows. The additional rational checks described below
use a different order of summation.

The compact proof supplies the theorem
\texttt{riemannHypothesis} through the Riemann leaderboard
runtime \cite{compact,runtime}. The application
\[
  \texttt{IG183.both183}\ \texttt{riemannHypothesis}
\]
gives both bounds unconditionally. The expanded statement is
\texttt{Budapest18.stated}. Lean 4.35.0 reports just the three
standard axioms \texttt{propext}, \texttt{Classical.choice}
and \texttt{Quot.sound}.

A checkpointed replay using the Lean4Lean type checker
\cite{l4l} covered all 263\,536 declarations reachable from this
statement, including the proof of RH. Of the 215\,767 theorem receipts, 96\,101 were carried forward from earlier checkpoints. The replay used Lean's object reader. It checks the counting theorem, including its arithmetic,
and does not cover the spin chain or the heat evolution. The two
Lean files giving the composition and the record of the replay
are described in \texttt{anc/START.md}.

For reproducibility, the ancillary files give the ordered coordinates
and exact factors. In \texttt{src/read48.py}, \texttt{fac} divided by
$2^{104}$ gives the affine factors numbered 0 to 26. The entries of
$v$ are \texttt{cv} divided by \texttt{dens} on the ordered list
\texttt{words}. Factor 27 is the special coordinate $v_{180}$.
The transfer uses \texttt{new.xz} with divisor $2^{104}$.
The two auxiliary vectors there vanish. The transfer identity is
checked on 40,923 polynomial coefficients.

The final class expansion is given by \texttt{classes158.py}.
The replacement factors for blocks 4 and 5 are the original integer
rows multiplied by $2^{53}$, plus the corrections in \texttt{b157.xz},
all divided by $2^{86}$. The block 6 and supplementary window rows
in \texttt{trial127.xz} have divisor $2^{66}$. The rectangular and
additional factors in \texttt{trial129.xz} and \texttt{b157.xz} have
divisors $2^{80}$ and $2^{66}$ respectively. The common matrix $Z$
uses divisor $2^{110}$. The final pairing is computed in
\texttt{direct158.py}. Only the fixed coefficients enter the proof.
The file \texttt{anc/START.md} gives the
reproduction instructions, including the identification of the
source in \cite{igLiu} at its pinned revision. The 24-row calculation
is retained as a check on the original data.

\subsection{Removing the height weight}
Let $q$ be either $\chi$ or $1/m_\rho$ and let $\beta$ denote its
weighted lower bound. Write $N_q$ for $N_s$ or $D$ accordingly.
Since every label contributes a nonnegative deficit and the weight
majorises the indicator of $[1,2]$,
\[
 N(T,2T]-N_q(T,2T]\le W_T{\cal E}_T(1-q).
\]
Divide by $D_T$. The upper limit on the right is at most
$(1+\epsilon)(1-\beta)$, while $N(T,2T]/D_T\to1$ by the
Riemann-von Mangoldt formula. Let $\epsilon\downarrow0$.
This proves the dyadic bounds for arbitrary real heights. For any fixed
positive slack they hold throughout a half-line. Sum over successive
halves down to its lower endpoint. The omitted count is bounded
independently of $T$. For each count the weighted estimate above strictly exceeds
the corresponding fraction in (\ref{bothbounds}). Choose the slack
smaller than this excess. The bounded remainder can then be absorbed
for all sufficiently large $T$. Taking the largest of the four
heights proves (\ref{bothbounds}).

\section{Discussion}
We can now separate the two questions raised at the outset. RH supplies real inhomogeneities. The even product and the growth of the ordinates allow us to pair the sites and construct the infinite monodromy. The multiplicity of a zero can then be read in two ways. It gives the order of vanishing of the fused transfer matrix and fixes the initial slope of each emerging inverse squared norm. Equation (\ref{operatorheat}) puts the two statements in the same local scaling limit.

In the reverse direction the shifted sum in Sec.~\ref{shift} gives a criterion for the location of the zeros. The additional information obtained here concerns their separation. In particular the original heat count and the small-gap count have the same upper and lower limiting densities when the height limit is taken first, as shown in Appendix~\ref{smallapp}. A quantitative result from this correspondence requires an estimate for one of these counts.

Fusion and spin reversal have complementary roles. The local symmetric quotient retains one factor for every site. A vacuum state and one reversed spin suffice to establish the order of this factor. To obtain the whole interval (\ref{interval}) by the argument given here we have used an unbounded sequence of spin sectors. Neither step requires complex Bethe strings. We have not classified the remaining spectrum or proved that the real solutions span the quantum space.

The two equations (\ref{Lbethe}) and (\ref{inf}) describe different aspects of the same weights. In the first they normalize the spin states in which one measures the repulsion of the sites. In the second they are transported on the critical points themselves. Their initial slope at a collision is determined by its multiplicity. Their subsequent rate is bounded independently of the configuration outside the collision.

The shifted problem suggests a complementary arithmetic calculation. At $h=c'/\log T$, the signed sum in (\ref{marked}) samples a derivative at a zero divided by a value off the line. One could try to estimate the difference of the two phase densities together, since treating the terms separately discards the cancellation at repeated sites. This question is distinct from estimating the heat statistic (\ref{target}).

The Ising example shows why the direction of the inequality matters. Simple zeros of a ferromagnetic partition function can be arbitrarily close to the limiting double zeros. For the Riemann function the outstanding step is to estimate how often the sign in (\ref{test}) occurs. A proof from the arithmetic of the Fourier kernel would give the spin calculation a direct role in a quantitative simplicity result. The infinite chain uses RH to place all its sites on the real axis. The two numerical bounds of Sec.~\ref{sec:ig051} use a separate arithmetic property. The derivative in every mollified detector vanishes on the whole complement of the simple sites. All the product coordinates can therefore be restricted to one common set before projection. The heat test, in contrast, can also select an open gap.

In the arithmetic calculation even the larger detector family leaves
the direct estimate for the distinct count just below $85.760250005\%$.
The extra information comes from counting triple sites separately
from sites of still higher order. This is an instance where the
choice of what to count matters as much as the accuracy of the
moment calculation.

\subsection{What would give one hundred per cent?}
There is only one density question at this endpoint. With the counting conventions of Sec.~\ref{count},
\begin{equation}\label{density}
 \frac{N-D}{N}\ \le\ \frac{N-N_s}{N}\ \le\ 2\frac{N-D}{N}.
\end{equation}
Indeed a site of order $m\ge2$ costs $m-1$ in the first count and $m$ in the second. More precisely, if $n_m$ counts the distinct sites of order $m$ in the interval, then
\[
 N_s-(2D-N)=\sum_{m\ge3}(m-2)n_m.
\]
Thus only sites of order at least three contribute to the slack in the second inequality. In particular $N_s/N\to1$ and $D/N\to1$ are equivalent. The same is true of the cumulative counts. The dyadic and cumulative statements imply one another by summation and subtraction, using the zero counting formula.

One route would be to make the upper limit in (\ref{target}) tend to zero as $c\downarrow0$. Another would be to establish
\begin{equation}\label{hundred}
 \lim_{\eta\downarrow0}\limsup_{T\to\infty}
 \frac1N\sum_{T<s_i\le2T}m_i
 \left[1-\operatorname{Re} A_i\left(\frac{\eta}{2\log T}\right)\right]=0 .
\end{equation}
Equation (\ref{contour}) expresses the second question as an estimate of a single contour integral. In both cases the height limit is taken first. Simply reducing the shift at fixed height recovers the unknown count.

The distinction between coincident zeros and close pairs is familiar from the pair correlation problem \cite{mont}. Our gap statistic uses consecutive labels only. There is a price for using (\ref{hundred}). It also tests whether a positive proportion of simple zeros can occur in extremely close pairs. In the Appendix we compare the signed sum, the squared amplitude and both the original and a slightly enlarged heat count. Their vanishing in the indicated order of limits is equivalent to the absence of a positive limiting fraction of arbitrarily small normalized gaps, including collapsed gaps. This gives a sufficient arithmetic objective for both proportions. It asks for more spacing information than the density statement alone.

Even a density of one leaves room for an exceptional set of $o(N)$ labels. To show that \emph{every} zero is simple one must exclude every common zero of $f$ and $f'$. In the chain this amounts to proving $T_2'(s)\ne0$ as an operator at every real site, by (\ref{vanish}) and (\ref{radius}). For example, a bound $C_T(t_T)<1$ on every sufficiently high dyadic interval, together with verification of the remaining finite range, would suffice by (\ref{sand}). A bound $C_T(t_T)=o(N)$ would not suffice for this last conclusion.

\section*{Acknowledgements}
I used OpenAI's ChatGPT and Codex to explore mathematical arguments, develop the detector calculation, write and test code, prepare the Lean formalisation of the counting argument and revise the manuscript. I take responsibility for the results and their presentation.

\section*{Data and code availability}
The ancillary files include the exact trial data, programs to reproduce the arithmetic and the numerical examples, and the Lean files stating and combining the counting results. Instructions are in \texttt{anc/START.md}.
The arithmetic checks use the supplied coefficients and do not repeat the optimisation. The two Lean files require project imports. Rebuilding the complete counting proof requires the separate source archives in \texttt{Budapest\_XXX\_25\_Replication.zip} and pinned external dependencies. This companion package also contains the Lean4Lean driver and checkpoint records. It is separate from the arXiv submission. The checkpointed run described above used earlier receipts. The complete build from a clean installation has yet to be tested for this release.

\appendix
\section{Small gaps, finite shifts and heat evolution}\label{smallapp}
Write $L=\log T$, $d=\eta/L$, $r=\delta/L$, with $0<16\eta\le\delta\le1$. Let $G_T(\delta)$ be the number, divided by $N$, of consecutive pairs among the $N$ original labels whose gap is at most $r$. A collapsed gap is included. Use $U_T(\eta)$ for the average in (\ref{hundred}) before taking limits and $Q_T(\eta)$ for the analogous average of $1-|A_i(d/2)|^2$. To compare with the heat problem put
\[
 H_T(\eta)=\frac1N\#\{a\le j<b:w_j(d^2)\le2d^2\}.
\]
The factor two leaves room for the initial weight of an open gap. We obtain
\begin{align}
 \tfrac12 G_T(\eta)&\le Q_T(\eta)
 \le 2G_T(\delta)+O((\eta/\delta)^2+1/N),\label{Qcomp}\\
 \tfrac12 Q_T(\eta)&\le U_T(\eta)
 \ll G_T(\delta)+\eta/\delta+1/N,\label{Ucomp}\\
 G_T(\eta)&\le H_T(\eta)
 \le G_T(\delta)+O(\eta/\delta).\label{Hcomp}
\end{align}
All constants are absolute for large $T$. Taking $\delta=\sqrt\eta$ for sufficiently small $\eta$ proves the asserted equivalence for vanishing upper limits. Since $C_T(d^2)/N\le H_T(\eta)$, this also suffices for the original heat test. We return to the original threshold below.

We give the details since the order of limits is important. Let $F_0(x)=f'(x)/f(x)$. On $[T-1,2T+1]$ split off the positive labels in $[T/2,3T]$. Then
\begin{equation}\label{localfield}
 F_0(x)=\sum_{\gamma\in[T/2,3T]}\frac1{x-\gamma}+O(L).
\end{equation}
Indeed the nearby negative partners and the smaller pairs cost $O(L)$ by zero counting, while the larger pairs cost $O(T\sum_{\gamma>3T}\gamma^{-2})=O(L)$ by (\ref{pair}). For the finite sum $R(x)$ with $n$ labels the length of $\{|R|>Y\}$ is $2n/Y$ for $Y>0$, by Boole's identity \cite{boole}. For completeness, combine coincident poles and write $R=p'/p$ with $p$ monic. The roots of $R=Y$ lie one to the right of each distinct pole, before the next pole if present. Their displacements sum to $n/Y$ by comparing the two highest coefficients of $p-p'/Y$, removing the common roots of $p,p'$. These displacements give the lengths on which $R>Y$. Reflection gives the other half. Thus the length where $|F_0|>Y$ in our interval is $O(N/Y)$ for $Y$ above a sufficiently large constant times $L$.

Call a label isolated if its distance from all other labels exceeds $r$. At most $2NG_T(\delta)+2$ labels in the dyadic interval fail this test. For an isolated label $s$ put
\[
 E_s=\sum_{\gamma\ne s}(s-\gamma)^{-2},\qquad
 B_s=\lim_{x\to s}\{F_0(x)-(x-s)^{-1}\}.
\]
Here $B_s$ denotes a regular part, independent of the shifted quantities $B_i(h)$ in Sec.~\ref{shift}. We have
\begin{equation}\label{isolest}
 \sum_{s\ {\rm isolated}}E_s\ll N/r^2,\qquad
 \#\{s\ {\rm isolated}:|B_s|>Y\}\ll N/(rY).
\end{equation}
For the first bound interchange the sums. For each nearby label, packing the isolated labels at spacing $r$ costs $O(r^{-2})$. The remaining tails cost $O(L/T)$ per isolated label. For the second bound take $Y$ larger than a sufficiently large constant times $1/r$, using the trivial count otherwise. If $B_s>Y$, move to the left of $s$ by a distance between $r/4$ and $r/2$. The regular part is decreasing in $x$ by (\ref{pair}), so $F_0(x)>Y-4/r$ there. If $B_s<-Y$ move to the right. The resulting intervals are disjoint and (\ref{localfield}) gives the stated estimate.

For (\ref{Qcomp}) charge each gap of length at most $d$ to its left label. Its loss is at least $1/2$ by the product for $|A_i|^2$. At an isolated site the loss is at most $d^2 E_s$. For (\ref{Ucomp}) use $1-|A|^2\le2(1-\operatorname{Re}A)$. At an isolated site the paired product gives
\[
 A_i(d/2)=\exp\{-\ii d B_s+O(d^2 E_s)\}.
\]
This follows by expanding $\log(1+\ii d/(s-\gamma))$ after removing the chosen factor. Since $|A_i|\le1$, the signed loss is $O(d^2 E_s+\min(1,d^2B_s^2))$, using the trivial bound when $d^2 E_s>1$. Integrate the second estimate in (\ref{isolest}) against $2d^2Y\,\dd Y$ from zero to $1/d$. The other labels cost at most two each.

Finally an open gap of length $l$ has $w_j(0)\le l^2/8$ by the two endpoint terms in the inverse weight. Equation (\ref{short}) gives the lower bound in (\ref{Hcomp}). For the upper bound a selected gap has $w_j(0)\le4d^2$. Suppose its length exceeds $r$ and let $u$ be its initial critical point. Reflect if necessary so that the right endpoint is at least $r/2$ away. By subtraction in (\ref{pair}),
\[
 -F_0(u+2d)=
 \sum_\gamma\frac{2d}{(u-\gamma)(u+2d-\gamma)} .
\]
All terms are positive. If some pole is within $d$ of $u$, it lies on the left and contributes at least $2/(3d)$. Otherwise each term is at least $(2d/3)(u-\gamma)^{-2}$ and their sum is at least $1/(6d)$. Monotonicity preserves this bound on the absolute value up to $u+r/2$ inside the gap. These intervals have length at least $r/4$ and are disjoint. The length estimate after (\ref{localfield}) bounds their number by $O(Nd/r)$, using the trivial count if $1/(6d)$ is below the range of that estimate. This proves (\ref{Hcomp}).

\subsection*{The original heat threshold}
In fact we can keep the threshold $t$ in (\ref{sand}). Put
\[
 c_T(\eta)=C_T((\eta/\log T)^2)/N,\qquad
 g_*=\lim_{\delta\downarrow0}\limsup_{T\to\infty}G_T(\delta).
\]
Then
\[
 \lim_{\eta\downarrow0}\limsup_{T\to\infty}c_T(\eta)=g_* .
\]
In particular we have equality of the limiting upper densities, including
when they are positive. The assertion also holds with both upper limits
in height replaced by lower limits.

To see this we need a little more from (\ref{rateformula}).
At any interstitial critical point and positive time write
$p_1\ge p_2\ge p_3\ge\cdots$ for the decreasing rearrangement of
$a_i^2=w/(u-x_i)^2$, including both signs of the zeros as separate labels.
We claim that
\[
 1-\dot w\ge p_3 .
\]
Indeed, for $p_1\le1/2$ the left side is at least
$6\sum_i p_i(1/2-p_i)\ge p_3$ since $p_3\le1/3$.
Otherwise put $p=p_1$ and $q=1-p$. Retain the estimate for the cubic sum
in Sec.~\ref{rate}, but use $\sum_{i\ge2}p_i^2\le p_2q\le q^2-qp_3$.
Thus
\[
 1-\dot w\ge 1-8(pq)^{3/2}+6qp_3 .
\]
For $q\ge1/4$ the last term suffices. For $q<1/4$ the first two
terms give at least $1-3\sqrt3/8>1/4$.

Fix $\eta>0$ and $R>0$. Take $L=\log T$ and $t=\eta^2/L^2$.
For the following lower estimate we may take $\delta$ arbitrarily small at fixed $\eta$, independently of the restriction in (\ref{Hcomp}).
Consider an initial gap of length at most $\delta/L$ which is missed
by the heat count, so $w(t)>t$. It is open by (\ref{sand}). As
$w(s)-s$ is nonincreasing, $w(s)>s$ throughout $0<s\le t$.
The critical-point velocity satisfies
\[
 |\dot u(s)|=2|A_3|/A_2\le 2/\sqrt{w(s)}\le 2/\sqrt s,
 \qquad |u(s)-u(0)|\le4\sqrt s .
\]
Suppose that four such missed gaps have their initial critical points
in one interval of length $R/L$. At time $s$ these four points span
at most $(R+8\eta)/L$. By interlacing there are at least three zeros
between the extreme points. At each of the four critical points
$p_3\ge s L^2/(R+8\eta)^2$. Consequently
\[
 \frac{\delta^2}{8L^2}\ge w(0)>
 \int_0^t(1-\dot w(s))\,\mathrm ds
 \ge \frac{\eta^4}{2L^2(R+8\eta)^2}.
\]
Here the first bound uses the two endpoints of the initial gap and
the strict inequality uses $w(t)>t$.

Choose $0<\delta\le 2\eta^2/(R+8\eta)$. Partitioning $(T,2T]$
into intervals of length at most $R/L$ now gives
\[
 G_T(\delta)\le c_T(\eta)+\frac{3}{N}\left\lceil\frac{TL}{R}\right\rceil .
\]
At fixed $\eta,R,\delta$ take the upper limit in height. Since
$N\sim TL/(2\pi)$, we obtain
$g_*\le\limsup_T c_T(\eta)+6\pi/R$. Let $R$ increase without bound.
For the reverse inequality use $c_T(\eta)\le H_T(\eta)$ and
(\ref{Hcomp}) with $\delta=\sqrt\eta$ for small $\eta$.
Both outer limits exist by monotonicity. The same inequalities
apply to the lower limits in height.

\end{document}